%% file: new_main.tex
\documentclass[sigconf,nonacm,screen,balance=false]{acmart}
\usepackage{balance}
\usepackage{array,booktabs,multirow,makecell,adjustbox,float,subcaption,graphicx}
\usepackage{tikz}
\usetikzlibrary{arrows.meta,calc}
\input{all_figs/figure_style.tex}

\setcopyright{none}
\newcommand{\tablesetup}{\small\setlength{\tabcolsep}{2pt}}
\begin{document}
\raggedbottom
\title{VigenFlow: A Full-Stack DiT Framework for Ryzen AI NPUs}
\author{Yazhe Zhang}
\email{yazhez@clemson.edu}
\affiliation{%
  \institution{Clemson University}
  \city{Clemson}
  \state{SC}
  \country{USA}
}
\author{Shouyu Du}
\email{shouyud@clemson.edu}
\affiliation{%
  \institution{Clemson University}
  \city{Clemson}
  \state{SC}
  \country{USA}
}
\author{Zhenyu Xu}
\email{zxu3@clemson.edu}
\affiliation{%
  \institution{Clemson University}
  \city{Clemson}
  \state{SC}
  \country{USA}
}
\author{Miaoxiang Yu}
\email{miaoxiy@clemson.edu}
\affiliation{%
  \institution{Clemson University}
  \city{Clemson}
  \state{SC}
  \country{USA}
}
\author{Dingjiang Yan}
\email{dingjiy@clemson.edu}
\affiliation{%
  \institution{Clemson University}
  \city{Clemson}
  \state{SC}
  \country{USA}
}
\author{Zhiheng Ni}
\email{zhihenn@clemson.edu}
\affiliation{%
  \institution{Clemson University}
  \city{Clemson}
  \state{SC}
  \country{USA}
}
\author{Qing Yang}
\email{qyang@uri.edu}
\affiliation{%
  \institution{University of Rhode Island}
  \city{Kingston}
  \state{RI}
  \country{USA}
}
\author{Tao Wei}
\email{twei2@clemson.edu}
\affiliation{%
  \institution{Clemson University}
  \city{Clemson}
  \state{SC}
  \country{USA}
}
\renewcommand{\shortauthors}{Zhang et al.}

\begin{abstract}
We present VigenFlow, a full-stack dataflow framework that accelerates
diffusion transformer (DiT) models for image generation and editing on
AMD Ryzen AI NPUs. The framework combines four complementary techniques.
\emph{ChunkAttn} multicasts keys and values across compute tiles
while keeping the online softmax state local to each tile.
The \emph{bandwidth-efficient GEMM} kernel (ATB-PR) keeps selected
weight tiles on chip for reuse across token blocks.
\emph{FlowCNN} accelerates
the variational autoencoder by forming convolution inputs on chip
and fusing elementwise operations with convolution. Through \emph{dataflow--runtime co-design}, we adapt
data transfers and attention masks to the output and reference
image sizes without recompiling compatible kernels.
For four-step $1024\times1024$ generation with 256-token prompts,
VigenFlow achieves end-to-end (E2E) speedups of $1.47\times$ on
FLUX.2-klein-4B (6.84\,s) and $1.25\times$ on FLUX.1-schnell
(18.2\,s) over the AMD Ryzen AI Software~1.8 NPU baseline.
VigenFlow also runs FLUX.2-klein-4B with 512-token prompts
(7.44\,s) and Z-Image-Turbo (17.04\,s), both unavailable in
the tested demo. Across the three models, VigenFlow
achieves $3.93$--$5.39\times$ E2E speedups over the integrated GPU and,
at the best power efficiency setting, achieves $3.12$--$4.17\times$ the
energy efficiency of the integrated GPU. For FLUX.2-klein-4B editing with
$1024\times1024$ input and output images, we measured an
E2E latency of 17.71\,s.
\end{abstract}

\maketitle

\input{sections/introduction}
\input{sections/background}

\input{sections/architecture}

\input{sections/evaluation}
\input{sections/conclusion}

\setlength{\bibsep}{0pt plus 0.5pt}
\bibliographystyle{ACM-Reference-Format}
\bibliography{references}
\end{document}

%% file: all_figs/figure_style.tex
\definecolor{ink}{HTML}{1F2A33}
\definecolor{sub}{HTML}{69727C}
\definecolor{panelline}{HTML}{CBD1D7}
\definecolor{wire}{HTML}{868E96}
\definecolor{gB}{HTML}{85BF37} \definecolor{gF}{HTML}{F3FAE8} \definecolor{gT}{HTML}{41690B}
\definecolor{bB}{HTML}{69A4E6} \definecolor{bF}{HTML}{EDF5FE} \definecolor{bT}{HTML}{0F4A82}
\definecolor{yB}{HTML}{D6AE33} \definecolor{yF}{HTML}{FDF6DE} \definecolor{yT}{HTML}{6B5206}
\definecolor{nB}{HTML}{A7AEB6} \definecolor{nF}{HTML}{F7F8FA}
\definecolor{pB}{HTML}{E28D98} \definecolor{pF}{HTML}{FDECEE} \definecolor{pT}{HTML}{AD2840}

\tikzset{
  lbl/.style={inner sep=0pt,align=center,text=ink,
    font=\rmfamily\fontsize{7.5}{8.8}\selectfont},
  card/.style={line width=1pt,rounded corners=3.5pt},
  cg/.style={card,draw=gB,fill=gF},
  cb/.style={card,draw=bB,fill=bF},
  cy/.style={card,draw=yB,fill=yF},
  cn/.style={card,draw=nB,fill=white},
  cp/.style={card,draw=pB,fill=pF},
  panel/.style={line width=0.9pt,draw=panelline,fill=white,rounded corners=7pt},
  wireA/.style={line width=1pt,draw=wire,rounded corners=2.5pt,
    -{Stealth[length=4.2pt,width=3.8pt]}},
}

\newcommand{\panel}[5]{%
  \draw[panel] ({#1},{#2}) rectangle ({#3},{#4});
  \node[anchor=west,draw=panelline,fill=white,line width=0.9pt,rounded corners=3.5pt,
    inner xsep=4.5pt,inner ysep=2.4pt,
    font=\rmfamily\bfseries\fontsize{8.3}{9.6}\selectfont] at ({#1+6},{#2}) {#5};}
\newcommand{\edgenote}[3]{%
  \node[anchor=east,fill=white,inner xsep=3pt,inner ysep=0pt,text=sub,
    font=\rmfamily\itshape\fontsize{6.8}{8}\selectfont] at ({#1},{#2}) {#3};}
\newcommand{\note}[1]{\rmfamily\itshape\color{sub}#1}

\newcommand{\icoDoc}[2]{%
  \draw[draw=ink,fill=white,line width=0.8pt] ({#1-6},{#2-8}) -- ({#1+2},{#2-8})
    -- ({#1+6},{#2-4}) -- ({#1+6},{#2+8}) -- ({#1-6},{#2+8}) -- cycle;
  \draw[draw=ink,line width=0.6pt] ({#1+2},{#2-8}) -- ({#1+2},{#2-4}) -- ({#1+6},{#2-4});
  \draw[bB,line width=0.9pt] ({#1-3.5},{#2-1}) -- ({#1+3.5},{#2-1});
  \draw[gB,line width=0.9pt] ({#1-3.5},{#2+2}) -- ({#1+1.5},{#2+2});
  \draw[yB,line width=0.9pt] ({#1-3.5},{#2+5}) -- ({#1+3.5},{#2+5});}
\newcommand{\icoImg}[2]{%
  \draw[draw=ink,fill=white,line width=0.8pt,rounded corners=1.5pt]
    ({#1-9},{#2-7.5}) rectangle ({#1+9},{#2+7.5});
  \fill[yB] ({#1+4},{#2-3}) circle (1.8);
  \fill[gB] ({#1-7.5},{#2+5.8}) -- ({#1-2.5},{#2-1}) -- ({#1+1},{#2+3.2})
    -- ({#1+3.5},{#2+1}) -- ({#1+7.5},{#2+5.8}) -- cycle;}
\newcommand{\icoCheck}[2]{%
  \fill[gT] ({#1},{#2}) circle (4.5);
  \draw[white,line width=1pt] ({#1-2.2},{#2}) -- ({#1-0.6},{#2+1.7}) -- ({#1+2.3},{#2-1.6});}
\newcommand{\icoBolt}[2]{%
  \draw[draw=ink,line width=0.5pt,fill=yB!70] ({#1+1},{#2-5.5}) -- ({#1-2.8},{#2+0.8})
    -- ({#1-0.2},{#2+0.8}) -- ({#1-1},{#2+5.5}) -- ({#1+2.8},{#2-0.8}) -- ({#1+0.2},{#2-0.8}) -- cycle;}
\newcommand{\icoChip}[3]{%
  \foreach \d in {-3,0,3} {
    \draw[ink,line width=0.7pt] ({#1+\d},{#2-7.5}) -- ({#1+\d},{#2+7.5});
    \draw[ink,line width=0.7pt] ({#1-7.5},{#2+\d}) -- ({#1+7.5},{#2+\d});}
  \draw[draw=ink,fill=#3,line width=0.8pt,rounded corners=1.2pt]
    ({#1-5.2},{#2-5.2}) rectangle ({#1+5.2},{#2+5.2});}
\newcommand{\icoGear}[2]{%
  \foreach \a in {0,45,...,315} {
    \draw[ink,line width=2pt] ($({#1},{#2})+(\a:4)$) -- ($({#1},{#2})+(\a:7)$);}
  \draw[draw=ink,fill=white,line width=1pt] ({#1},{#2}) circle (4.6);
  \draw[ink,line width=0.8pt] ({#1},{#2}) circle (1.7);}
\newcommand{\icoLock}[2]{%
  \draw[ink,line width=1.1pt] ({#1-3},{#2}) -- ({#1-3},{#2-3})
    .. controls ({#1-3},{#2-7}) and ({#1+3},{#2-7}) .. ({#1+3},{#2-3}) -- ({#1+3},{#2});
  \draw[draw=ink,fill=yF,line width=0.9pt,rounded corners=1pt]
    ({#1-5},{#2-1}) rectangle ({#1+5},{#2+6.5});
  \fill[ink] ({#1},{#2+2.5}) circle (1.2);}

%% file: sections/introduction.tex
\section{Introduction}
Diffusion transformer (DiT) models generate images by progressively
removing noise from a latent representation, guided by a text
prompt~\cite{ho2020denoising,peebles2023scalable,yang2023diffusion}.
On client devices, repeated transfers of model weights and intermediate
activations between the processor and external memory make it difficult
to achieve both low latency and low energy per image. Neural processing
units (NPUs) can reduce this traffic by sharing data across compute
tiles~\cite{hunhoff2025efficiency}. The challenge for end-to-end (E2E)
inference is to exploit such data reuse across the text encoder, denoiser,
and variational autoencoder (VAE), whose data access patterns differ.

Zhang et al.~\cite{zhang2026efficient} mapped DiT denoising to the
AMD Ryzen AI NPU but ran text encoding and VAE decoding on the CPU
(Section~\ref{sec:related}). In this work, we present
VigenFlow (\emph{visual generation dataflow}),\footnote{Releases and
setup guide at \url{https://github.com/jia1217/vigenflow}.}
a full-stack dataflow framework for DiT-based image generation and
editing. VigenFlow extends NPU execution to text-encoder projections
and to VAE convolutions, including those that encode reference images
for editing. It shares data across the two-dimensional AI Engine
(AIE) array through its programmable interconnect and direct
memory access (DMA) engines~\cite{rosti2025unlocking,rico2024amd}.
With only 64\,KiB of local data memory per compute tile, careful data
placement and reuse are essential.

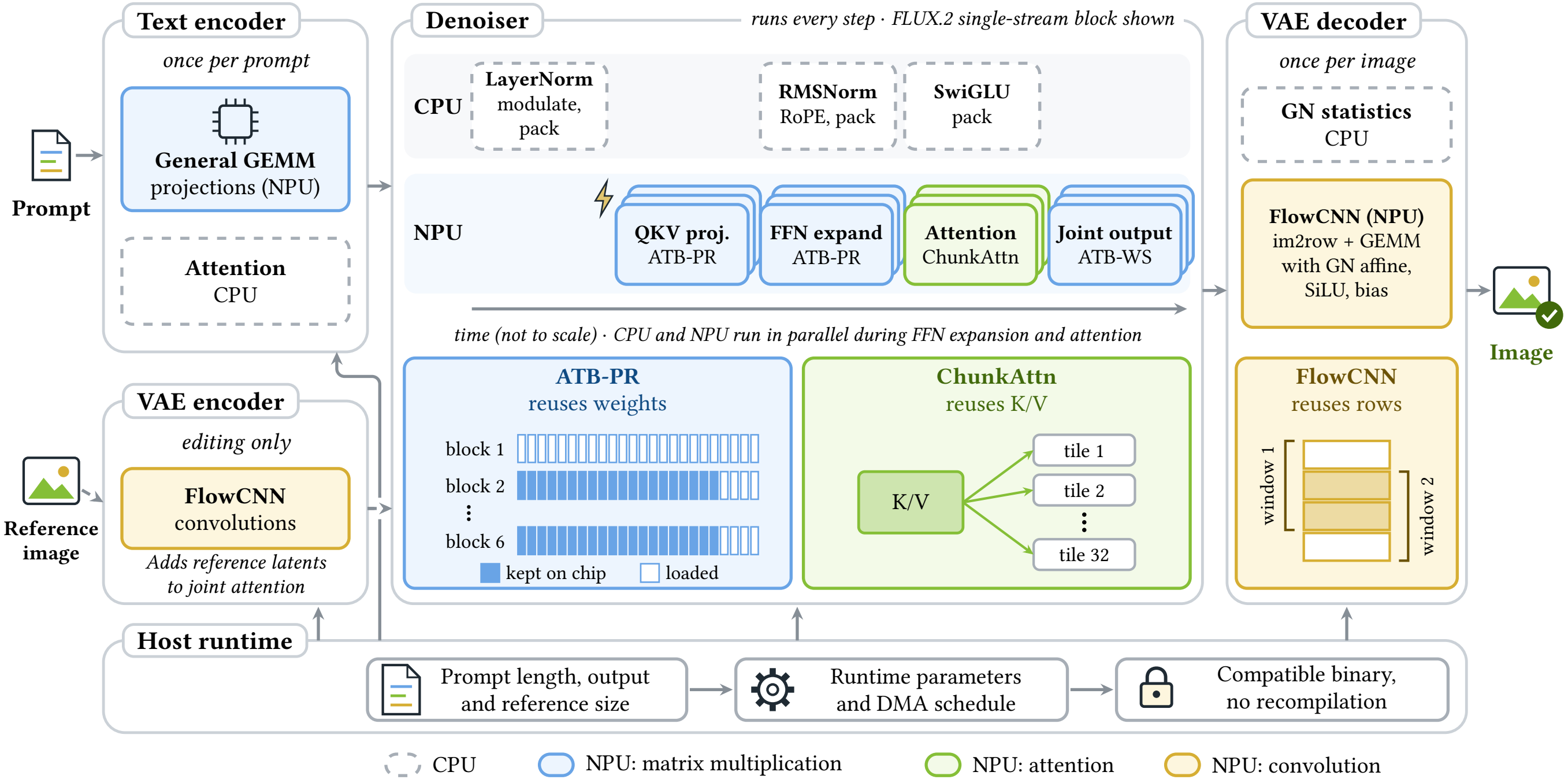
\begin{figure*}[t]
  \centering
  \input{all_figs/vigenflow_overview.tex}
  \caption{VigenFlow overview, using FLUX.2-klein-4B as the example. The
  VAE encoder runs only for image editing. The denoiser panel shows one
  single-stream block; double-stream blocks are omitted. The host runtime
  generates schedules for every NPU operator, including those in the text
  encoder.}
  \Description{The text encoder, the denoiser and the VAE decoder run in
  sequence, and a VAE encoder supplies reference latents during editing.
  In the denoiser, CPU preprocessing overlaps with NPU projections and
  attention. ATB-PR reuses weights, ChunkAttn reuses keys and values, and
  FlowCNN reuses input rows. A host runtime sets parameters and transfer
  schedules for compiled binaries.}
  \label{fig:overview}
\end{figure*}

We profile FLUX.2-klein-4B~\cite{flux2-klein-2026} at $1024\times1024$
resolution with a 512-token prompt, which gives 4,608 tokens. Four
denoising steps account for 79.4\% of E2E latency
(Tables~\ref{tab:runtime_breakdown} and~\ref{tab:e2e_more}). Within each step, general matrix
multiplications (GEMMs) and joint attention account for 61.4\% and
23.7\% of the time, respectively (Table~\ref{tab:runtime_breakdown}).
In feed-forward GEMMs, successive token blocks use the same weights, so
reloading the weights for each block repeats off-chip transfers. In
joint attention, the number of scores grows quadratically with sequence
length: adding a $1024\times1024$ reference image for editing raises the
storage for a full bfloat16 (BF16) score matrix from 40.5 to 144.5\,MiB
per head.

These patterns guide what we keep on chip (Figure~\ref{fig:overview}).
We make four main contributions.
\begin{itemize}
  \item \textbf{ChunkAttn.} We map tiled
  attention~\cite{dao2022flashattention} onto the AIE array by splitting
  queries across compute tiles and multicasting keys and values to them.
  Each tile keeps its softmax state locally, so the full score matrix is
  never stored. Masking lets one kernel support different token lengths.

  \item \textbf{Bandwidth-efficient GEMM.} We propose ATB-PR, which
  extends asymmetric tile buffering (ATB)~\cite{wang2025can} by keeping
  part of the weights on chip across token blocks. This reduces off-chip
  reads and improves throughput over weight streaming.

  \item \textbf{FlowCNN.} We design a streaming dataflow for VAE
  convolutions that forms input patches on chip, reuses the rows shared by
  neighboring windows, and can fuse elementwise operations with the
  convolution.

  \item \textbf{Dataflow--runtime co-design.} We fix data reuse at compile
  time and let the host set loop counts, attention masks, and data
  transfers for each image size. The same kernels thus serve generation
  and editing without recompilation.
\end{itemize}

We evaluate VigenFlow on an AMD Ryzen AI~9 HX~PRO~370
platform~\cite{amd_ryzen_ai_9_hx_pro_370}. For four-step
$1024\times1024$ generation with 256-token prompts, it is $1.47\times$
faster than the AMD Ryzen AI Software~1.8 NPU
baseline~\cite{amd_ryzenai_sd_demo_2026} on FLUX.2-klein-4B and
$1.25\times$ faster on FLUX.1-schnell~\cite{flux2024}
(Table~\ref{tab:e2e_latency}). It also runs FLUX.2-klein-4B with
512-token prompts and Z-Image-Turbo~\cite{cai2025z}, both unavailable in
that baseline. Across the three models, VigenFlow achieves
$3.93$--$5.39\times$ E2E speedups over the integrated Radeon~890M GPU
(iGPU) and, at the best power efficiency setting, $3.12$--$4.17\times$
its energy efficiency (Table~\ref{tab:e2e_latency}). Overall PRISM-Bench
scores are 0.8--2.2 points below those of the iGPU
(Table~\ref{tab:prism_bench}).

%% file: all_figs/vigenflow_overview.tex
\begin{tikzpicture}[x=1pt,y=-1pt,every node/.style={lbl,text=black}]
\colorlet{sub}{black} 
\path[use as bounding box] (0,-4) rectangle (506,256);

\icoDoc{13}{52}  \node at (13,70) {\bfseries Prompt};
\icoImg{13}{158} \node[font=\rmfamily\bfseries\fontsize{6.8}{7.8}\selectfont] at (13,178) {Reference\\image};
\icoImg{492}{96} \icoCheck{501}{104} \node[text=gT] at (492,117) {\bfseries Image};

\panel{30}{8}{116}{116}{Text encoder}
\node at (73,22) {\note{once per prompt}};
\draw[cb] (36,30) rectangle (110,70);
\icoChip{73}{41}{bF}
\node at (73,58.5) {\bfseries General GEMM\\projections (NPU)};
\draw[cn,dashed] (36,79) rectangle (110,107);
\node at (73,93) {\bfseries Attention\\CPU};

\panel{30}{132}{116}{198}{VAE encoder}
\node at (73,146) {\note{editing only}};
\draw[cy] (36,154) rectangle (110,180);
\node at (73,167) {\bfseries FlowCNN\\convolutions};
\node[font=\rmfamily\itshape\fontsize{6.8}{8}\selectfont,text=sub] at (73,185) {Adds reference latents};
\node[font=\rmfamily\itshape\fontsize{6.8}{8}\selectfont,text=sub] at (73,193) {to joint attention};

\panel{124}{8}{388}{198}{Denoiser}
\edgenote{382}{8}{runs every step $\cdot$ FLUX.2 single-stream block shown}
\fill[nF,rounded corners=4pt] (128,19) rectangle (384,53);
\fill[bF!60,rounded corners=4pt] (128,58) rectangle (384,97);
\node at (139,36) {\bfseries CPU};
\node at (139,77) {\bfseries NPU};
\foreach \x/\t in {150/{\textbf{LayerNorm}\\modulate,\\pack}, 244/{\textbf{RMSNorm}\\RoPE, pack}, 291/{\textbf{SwiGLU}\\pack}} {
  \draw[cn,dashed] (\x,22) rectangle ({\x+44},50);
  \node[font=\rmfamily\fontsize{6.8}{8}\selectfont] at ({\x+22},36) {\t};}
\foreach \x/\s/\t in {197/cb/{\textbf{QKV proj.}\\ATB-PR}, 244/cb/{\textbf{FFN expand}\\ATB-PR},
    291/cg/{\textbf{Attention}\\ChunkAttn}, 338/cb/{\textbf{Joint output}\\ATB-WS}} {
  \draw[\s] ({\x+4},62) rectangle ({\x+47},88);
  \draw[\s] ({\x+2},65) rectangle ({\x+45},91);
  \draw[\s] ({\x},68) rectangle ({\x+43},94);
  \node[font=\rmfamily\fontsize{6.8}{8}\selectfont] at ({\x+21.5},81) {\t};}
\icoBolt{193}{66}
\draw[wireA] (150,102) -- (383,102);
\node[font=\rmfamily\itshape\fontsize{6.6}{8}\selectfont,text=sub] at (256,111)
  {time (not to scale) $\cdot$ CPU and NPU run in parallel during FFN expansion and attention};
\panel{396}{8}{474}{198}{VAE decoder}
\node at (435,22) {\note{once per image}};
\draw[cn,dashed] (401,30) rectangle (469,54);
\node at (435,42) {\bfseries GN statistics\\CPU};
\draw[cy] (401,60) rectangle (469,108);
\node[font=\rmfamily\fontsize{6.8}{8}\selectfont] at (435,84)
  {\textbf{FlowCNN (NPU)}\\im2row + GEMM\\with GN affine,\\SiLU, bias};

\draw[cb] (128,118) rectangle (254,193);
\draw[cg] (258,118) rectangle (384,193);
\draw[cy] (399,118) rectangle (471,193);
\foreach \x/\c/\k/\d in {191/bT/ATB-PR/weights, 321/gT/ChunkAttn/{K/V}, 435/yT/FlowCNN/rows} {
  \node[text=\c] at (\x,129.5) {\textbf{\k}\\reuses \d\strut};} 
\foreach \y/\n/\kept in {143/1/0, 155/2/20, 173/6/20} {
  \node[anchor=east,font=\rmfamily\fontsize{6.6}{8}\selectfont] at (161,{\y+4.5}) {block \n};
  \foreach \k in {0,...,23} {
    \ifnum\k<\kept
      \draw[draw=bB,fill=bB,line width=0.5pt] ({165+3.3*\k},\y) rectangle ++(2.4,9);
    \else
      \draw[draw=bB,fill=white,line width=0.5pt] ({165+3.3*\k},\y) rectangle ++(2.4,9);
    \fi}}
\foreach \y in {166.5,168.5,170.5} {\fill[sub] (149,\y) circle (0.6);}
\draw[draw=bB,fill=bB,line width=0.5pt] (153,185) rectangle ++(6,6);
\node[anchor=base west,font=\rmfamily\fontsize{6.4}{7.5}\selectfont] at (161,190) {kept on chip};
\draw[draw=bB,fill=white,line width=0.5pt] (205,185) rectangle ++(6,6);
\node[anchor=base west,font=\rmfamily\fontsize{6.4}{7.5}\selectfont] at (213,190) {loaded};
\foreach \x/\c/\f/\s/\u/\n in {276/gB/gB!40/{K/V}/tile/32} {
  \draw[draw=\c,fill=\f,line width=0.9pt,rounded corners=2pt] (\x,155) rectangle ({\x+34},175);
  \node at ({\x+17},165) {\s};
  \foreach \y/\i in {143/1, 156/2, 177/\n} {
    \draw[draw=nB,fill=white,line width=0.8pt,rounded corners=2pt] ({\x+57},\y) rectangle ({\x+90},{\y+10});
    \node[font=\rmfamily\fontsize{6.6}{8}\selectfont] at ({\x+73.5},{\y+5}) {\u\ \i};
    \draw[draw=\c,line width=0.8pt,-{Stealth[length=3.4pt,width=3pt]}] ({\x+34},165) -- ({\x+57},{\y+5});}
  \foreach \y in {169,171.5,174} {\fill[sub] ({\x+73.5},\y) circle (0.7);}}
\foreach \y/\f in {145/white, 155/yB!45, 165/yB!45, 175/white} {
  \draw[draw=yB,fill=\f,line width=0.8pt] (421,\y) rectangle (449,{\y+9});}
\draw[yT,line width=0.8pt] (418,145) -- (415,145) -- (415,174) -- (418,174);
\draw[yT,line width=0.8pt] (452,155) -- (455,155) -- (455,184) -- (452,184);
\node[rotate=90,font=\rmfamily\fontsize{6.4}{7.5}\selectfont] at (409,159.5) {window 1};
\node[rotate=90,font=\rmfamily\fontsize{6.4}{7.5}\selectfont] at (461,169.5) {window 2};

\draw[wireA] (21,52) -- (30,52);
\draw[wireA,dashed] (23,161) -- (30,165);
\draw[wireA] (116,62) -- (124,62);
\draw[wireA,dashed] (116,167) -- (124,167);
\draw[wireA] (388,96) -- (396,96);
\draw[wireA] (474,96) -- (482,96);

\panel{30}{210}{474}{240}{Host runtime}
\draw[cn] (116,216) rectangle (220,236);
\icoDoc{127}{226}
\node at (174,226) {Prompt length, output\\and reference size};
\draw[cn] (236,216) rectangle (344,236);
\icoGear{248}{226}
\node at (298,226) {Runtime parameters\\and DMA schedule};
\draw[cn] (360,216) rectangle (468,236);
\icoLock{373}{225}
\node at (422,226) {Compatible binary,\\no recompilation};
\draw[wireA] (221,226) -- (235,226);
\draw[wireA] (345,226) -- (359,226);
\foreach \x in {100,256,435} {\draw[wireA] (\x,210) -- (\x,199);}
\draw[wireA] (120,210) -- (120,124) -- (106,124) -- (106,116);
\draw[white,line width=3.4pt] (120,163.5) -- (120,170.5);
\draw[wireA,dashed] (116,167) -- (124,167);

\foreach \x/\s/\t in {122/{cn,dashed}/CPU, 172/cb/{NPU: matrix multiplication}, 298/cg/{NPU: attention}, 376/cy/{NPU: convolution}} {
  \expandafter\draw\expandafter[\s] (\x,247) rectangle ({\x+11},254);
  \node[anchor=west] at ({\x+15},250.5) {\t};}
\end{tikzpicture}%

%% file: sections/background.tex
\section{Background and Related Work}
\subsection{AMD Ryzen AI NPU Architecture}

\begin{figure}[t]
  \centering
  \input{all_figs/npu_architecture.tex}
  \caption{Ryzen AI NPU architecture.}
  \label{fig:npu_architecture_updated}
  \Description{A mesh of compute tiles sits above memory and shim
  tiles. Squares denote stream switches. In the center column, upward
  arrows trace input A from DRAM through a shim tile, memory-tile L2
  and compute-tile L1 to the AIE core. Downward arrows trace output C
  from the core through L1 and L2 to DRAM.}
\end{figure}
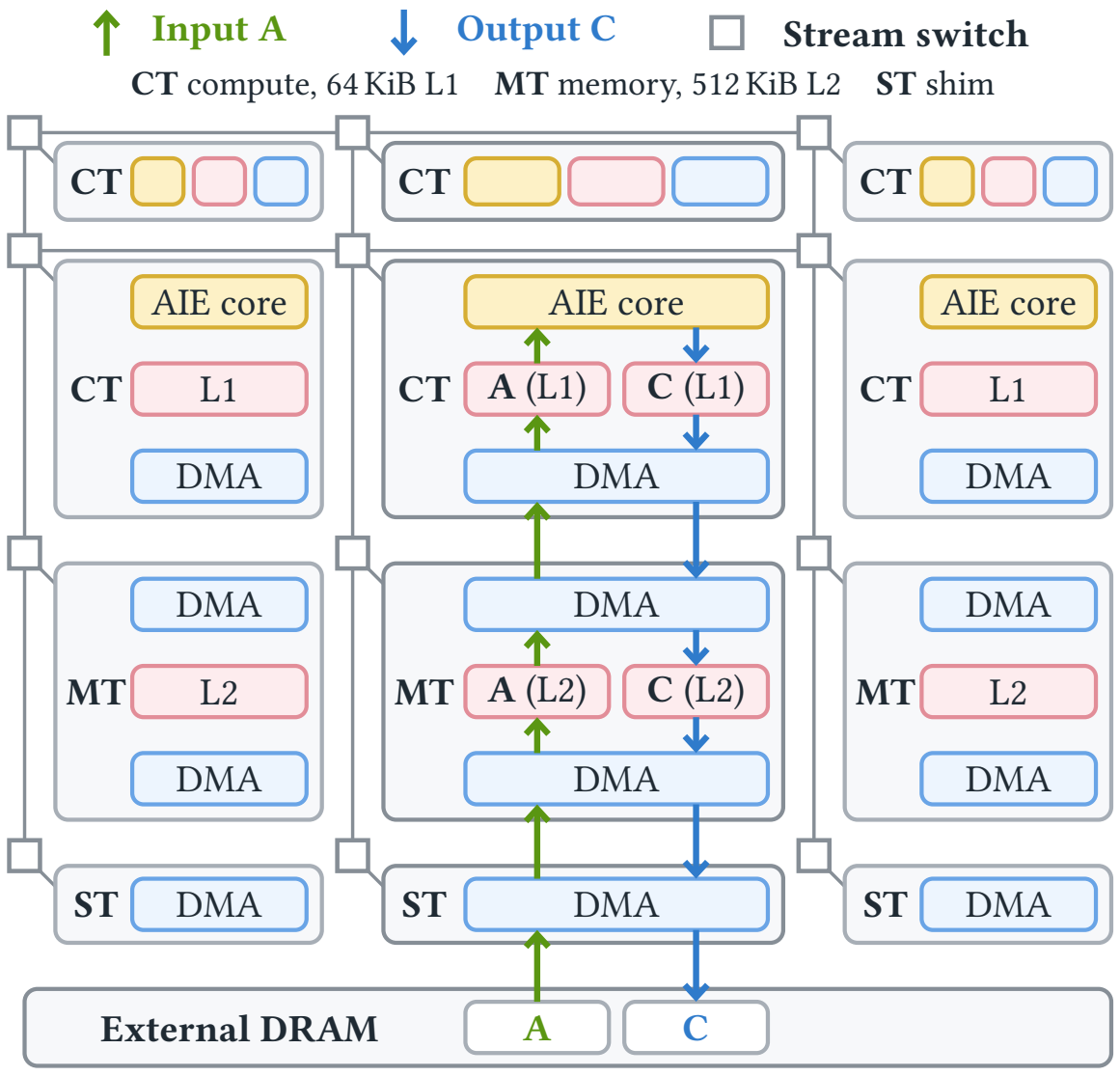

The Ryzen AI NPU distributes computation and storage across a
two-dimensional array of tiles. Figure~\ref{fig:npu_architecture_updated}
shows part of the array. A programmable stream interconnect links
three types of tiles, each with a distinct role in moving data
between external DRAM and the AIE cores.

Compute tiles (CTs) execute the kernels. Each CT contains an AIE core,
64\,KiB of local data memory (L1) organized into eight banks, DMA
engines, and hardware locks. The core combines scalar control and
SIMD vector operations under a VLIW execution model and supports
low-precision formats such as INT4 and BF16~\cite{amd_versal_aie_ml_guide},
as well as block floating-point (BFP16)~\cite{amd_bfp16_2025}.

Below the compute array, each memory tile (MT) provides 512\,KiB
of on-chip memory (L2), DMA engines, and locks. An MT can stage a
weight tile in L2 and multicast it to several CTs, allowing them
to reuse the same data from a single DRAM read. Shim tiles (STs)
connect the stream interconnect to external DRAM.

\subsection{Data Movement and Synchronization}

DMA transfers can overlap with AIE computation. A memory-to-stream
(MM2S) channel reads a buffer and sends its contents over a circuit-
or packet-switched route. A stream-to-memory (S2MM) channel writes
the incoming data to memory. Each CT and ST has two channels per
direction, and each MT has six~\cite{amd_xilinx_mliraie_2025}.

In Figure~\ref{fig:npu_architecture_updated}, the ST streams input
$\mathbf{A}$ from DRAM to the MT, which stages it in L2. The MT
then streams $\mathbf{A}$ to the CT's L1 for the AIE core.
Output $\mathbf{C}$ follows the reverse path through L2 to DRAM.

A buffer descriptor (BD) specifies the address, length, and access
pattern of a DMA transfer~\cite{amd_versal_aie_ml_guide}. Dimensions
and strides let the DMA engine change a tensor's layout in transit.
Iteration offsets advance the starting address between transfers,
and chains of BDs let the engine execute a sequence of transfers
without host intervention.

Hardware locks coordinate access to buffers in L1 and L2. With
double buffering, for example, the DMA engine fills one buffer
while the AIE core consumes the other. The locks prevent the core
from reading incomplete data or the DMA engine from overwriting
data still in use. The host runtime waits for DMA completion before
using the results.

\subsection{DiT Inference Pipeline}

FLUX.2-klein-4B~\cite{flux2-klein-2026},
FLUX.1-schnell~\cite{flux2024}, and Z-Image-Turbo~\cite{cai2025z}
all generate images in three stages. The text encoder processes
the prompt once, the denoiser repeatedly refines the image latents,
and the VAE decoder converts the final latents to pixels.

\paragraph{Conditioning.}
To encode the prompt, FLUX.1-schnell uses CLIP and
T5~\cite{openai_clip_2021,google_t5_2021}, while FLUX.2-klein-4B
and Z-Image-Turbo use Qwen3-4B~\cite{yang2025qwen3}. For editing,
the FLUX.2-klein-4B VAE encoder converts the reference image into
latents that supply additional tokens for joint attention.

\paragraph{Iterative denoising.}
The sampler starts from Gaussian noise. At each step, the DiT
predicts a velocity field from the current latents, the timestep,
and the conditioning features. The sampler uses this prediction to
update the latents for the next step.

Both FLUX denoisers begin with double-stream blocks. Each block
uses separate query, key, and value (QKV) projections for text
and image tokens, then computes attention jointly over both
modalities. The two streams retain separate output projections
and feed-forward networks (FFNs).

The denoiser then concatenates the text and image tokens into a
single sequence. In each single-stream block, the attention and
FFN branches operate in parallel on this sequence. The block
concatenates their output features, applies a shared projection,
and performs a gated residual update. These independent branches
allow the CPU and NPU to work concurrently
(Figure~\ref{fig:overview}).

Both FLUX models use rotary position embeddings (RoPE), a hidden
dimension of 3,072, and 24 attention heads of dimension 128. FLUX.2-klein-4B uses 5 double-stream and
20 single-stream blocks with Swish-gated linear unit (SwiGLU) FFNs. FLUX.1-schnell uses
19 and 38 blocks, respectively, with GELU FFNs.

Z-Image-Turbo uses a Scalable Single-Stream Diffusion Transformer
(S3-DiT). A context refiner processes the text features, and a
noise refiner processes the noisy image tokens. Each refiner
contains two Transformer blocks. After concatenation, the tokens
pass through 30 shared Transformer blocks with joint self-attention,
SwiGLU FFNs, RMSNorm, and timestep-dependent modulation.

\paragraph{VAE decoding.}
All three decoders use spatial attention, progressive upsampling,
and convolutional residual blocks. Each residual block contains
two sequences of group normalization (GN), sigmoid linear unit (SiLU),
and Conv2D, plus a skip connection. The
FLUX.1-style VAE in FLUX.1-schnell and Z-Image-Turbo has 16 latent
channels, compared with 32 in FLUX.2-klein-4B.

The FLUX.2 decoder takes a latent tensor of
shape $32\times128\times128$. An input convolution feeds two
residual blocks separated by spatial attention. The four decoding
stages use 512, 512, 256, and 128 channels. Three upsampling
operations double each spatial dimension in turn to produce a
$1024\times1024$ RGB image.

Computation in these models reuses weights across token blocks, keys and values
across queries, and input rows across convolution windows.
We exploit these patterns in GEMM (Section~\ref{sec:atb-gemm}),
ChunkAttn (Section~\ref{sec:chunkattn}), and FlowCNN
(Section~\ref{sec:flowcnn}).

\subsection{Related Work}
\label{sec:related}

Zhang et al.~\cite{zhang2026efficient} ran DiT denoising on the Ryzen AI
NPU for FLUX.1-schnell and Z-Image-Turbo. VigenFlow also accelerates the
text encoder and VAE, and adds FLUX.2-klein-4B generation and editing.
Wang et al.~\cite{wang2025can} size the input and output buffers within a
CT separately. We keep their CT configuration but reorder the output
blocks, so that weights can stay on chip.
Xu et al.~\cite{xu2025tile} pipeline stencil computation across AIE
tiles at constant memory bandwidth, whereas VigenFlow reuses weights, keys and
values, and input rows on chip.
FlashAttention~\cite{dao2022flashattention,dao2023flashattention2} tiles
attention on GPUs, whereas ChunkAttn distributes it across the AIE array
using online softmax~\cite{milakov2018online}.

%% file: all_figs/npu_architecture.tex
\begingroup
\definecolor{npuCore}{HTML}{FDF1C6}%
\definecolor{npuIn}{HTML}{5A9612}%
\definecolor{npuOut}{HTML}{2F7BCB}%
\newcommand{\npuPart}[6]{%
  \draw[#5] ({#1},{#3}) rectangle ({#2},{#3+#4});
  \node at ({(#1+#2)/2},{#3+#4/2}) {#6};}%
\begin{tikzpicture}[x=1pt,y=-1pt,every node/.style={lbl},
  tile/.style={draw=nB,fill=nF,line width=0.8pt,rounded corners=2.5pt},
  part/.style={line width=0.8pt,rounded corners=2.2pt},
  core/.style={part,draw=yB,fill=npuCore},
  mem/.style={part,draw=pB,fill=pF},
  dma/.style={part,draw=bB,fill=bF},
  sw/.style={draw=wire,fill=white,line width=0.85pt},
  inA/.style={draw=npuIn,line width=1.2pt,-{Straight Barb[length=2.4pt,width=4.4pt]}},
  outC/.style={draw=npuOut,line width=1.2pt,-{Straight Barb[length=2.4pt,width=4.4pt]}}]
\path[use as bounding box] (0,0) rectangle (218,208);

\draw[inA] (20,10) -- (20,1);   \node[text=npuIn] at (42,5.5) {\bfseries Input A};
\draw[outC] (78,1) -- (78,10);  \node[text=npuOut] at (104,5.5) {\bfseries Output C};
\draw[sw] (138,2.5) rectangle (144,8.5); \node at (176,5.5) {\bfseries Stream switch};
\node[font=\rmfamily\fontsize{6.8}{8}\selectfont] at (109,16)
  {\textbf{CT} compute, 64\,KiB L1\quad \textbf{MT} memory, 512\,KiB L2\quad
   \textbf{ST} shim};

\foreach \x in {4,68,158} {\draw[wire,line width=0.65pt] (\x,25) -- (\x,166);}
\foreach \y in {25,48} {\draw[wire,line width=0.65pt] (4,\y) -- (158,\y);}
\foreach \x in {4,68,158} {
  \foreach \y in {25,48,107,166} {
    \draw[wire,line width=0.65pt] (\x,\y) -- ({\x+7},{\y+7});
    \draw[sw] ({\x-3},{\y-3}) rectangle ({\x+3},{\y+3});}}

\foreach \ty/\h/\ny/\name in {27/15/34.5/CT, 50/50/75/CT, 109/50/134/MT, 168/15/175.5/ST} {
  \foreach \x/\w/\edge in {10/52/nB, 74/78/wire, 164/52/nB} {
    \draw[tile,draw=\edge] (\x,\ty) rectangle ({\x+\w},{\ty+\h});
    \node at ({\x+8},\ny) {\bfseries \name};}}

\foreach \a/\w in {25/10, 90/18.3, 179/10} {
  \draw[core] (\a,30) rectangle ({\a+\w},39);
  \draw[mem]  ({\a+\w+2},30) rectangle ({\a+2*\w+2},39);
  \draw[dma]  ({\a+2*\w+4},30) rectangle ({\a+3*\w+4},39);}

\foreach \a/\b in {25/59, 179/213} {
  \npuPart{\a}{\b}{53}{10}{core}{AIE core}
  \npuPart{\a}{\b}{70}{10}{mem}{L1}
  \npuPart{\a}{\b}{87}{10}{dma}{DMA}
  \npuPart{\a}{\b}{112}{10}{dma}{DMA}
  \npuPart{\a}{\b}{129}{10}{mem}{L2}
  \npuPart{\a}{\b}{146}{10}{dma}{DMA}
  \npuPart{\a}{\b}{170.5}{10}{dma}{DMA}}
\npuPart{90}{149}{53}{10}{core}{AIE core}
\npuPart{90}{118}{70}{10}{mem}{\textbf{A} (L1)}
\npuPart{121}{149}{70}{10}{mem}{\textbf{C} (L1)}
\npuPart{90}{149}{87}{10}{dma}{DMA}
\npuPart{90}{149}{112}{10}{dma}{DMA}
\npuPart{90}{118}{129}{10}{mem}{\textbf{A} (L2)}
\npuPart{121}{149}{129}{10}{mem}{\textbf{C} (L2)}
\npuPart{90}{149}{146}{10}{dma}{DMA}
\npuPart{90}{149}{170.5}{10}{dma}{DMA}

\draw[tile,draw=wire] (4,192) rectangle (216,207);
\node at (46,199.5) {\bfseries External DRAM};
\npuPart{90}{118}{194.5}{10}{part,draw=nB,fill=white}{\textcolor{npuIn}{\textbf{A}}}
\npuPart{121}{149}{194.5}{10}{part,draw=nB,fill=white}{\textcolor{npuOut}{\textbf{C}}}

\foreach \a/\b in {194.5/180.5, 170.5/156, 146/139, 129/122, 112/97, 87/80, 70/63} {
  \draw[inA] (104,\a) -- (104,\b);}
\foreach \a/\b in {63/70, 80/87, 97/112, 122/129, 139/146, 156/170.5, 180.5/194.5} {
  \draw[outC] (135,\a) -- (135,\b);}
\end{tikzpicture}%
\endgroup

%% file: sections/architecture.tex
\section{Architecture Design}
Text encoding and iterative denoising share core operators, including
GEMM, attention, normalization, and elementwise nonlinearities. We first
describe how we divide these operators between the CPU and NPU and how we
map VAE convolutions to the NPU.
Section~\ref{sec:runtime-shapes} then explains how the host adapts
these mappings to different output and reference image sizes.

\subsection{Transformer Acceleration}

We use FLUX.2-klein-4B as a representative model
for text encoding and denoising.
Its Qwen3-4B text encoder has 36 Transformer
layers and runs once per prompt.

The denoiser is a separate Transformer with 5 double-stream and 20
single-stream blocks. It runs at every denoising step and reuses the same
text-conditioning features across all steps. For
image editing, it also takes conditioning latents produced by the VAE encoder.
The NPU executes the GEMMs of both models. Text-encoder projections use General
GEMM, our kernel with BFP16 inputs and BF16 partial sums and outputs.
Text-encoder attention runs on the CPU, and denoiser attention runs on
the NPU with ChunkAttn.

\subsubsection{Bandwidth-Efficient GEMM (ATB-PR)}
\label{sec:atb-gemm}

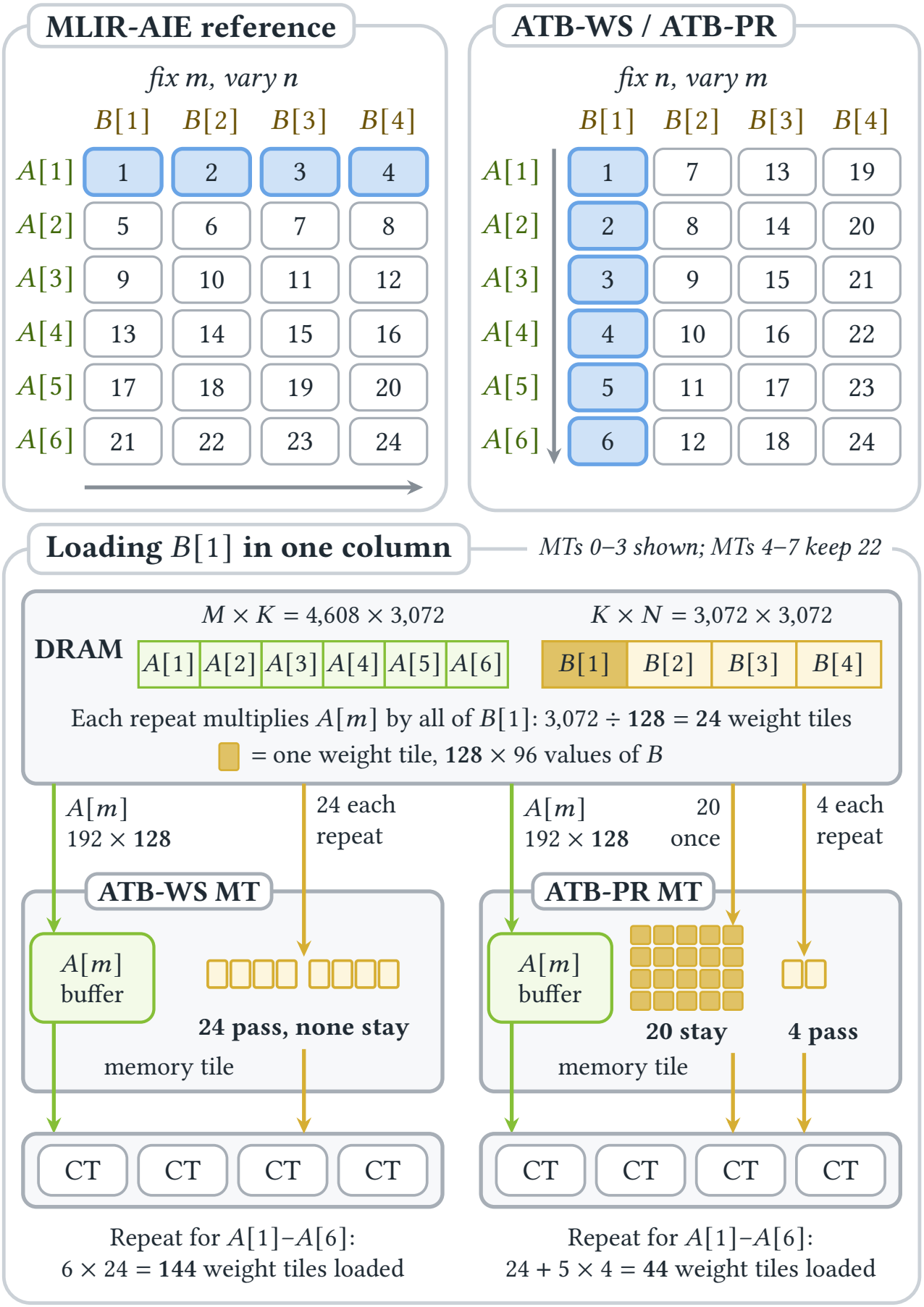
\begin{figure}[t]
  \centering
  \input{all_figs/atb_loop_order.tex}
  \caption{Loop order and partial weight residency (ATB-PR) for the
    FLUX.2 query projection.}
  \label{fig:atb-loop-order}
  \label{fig:atb-residency}
  \Description{Top: two grids of A[1] to A[6] by B[1] to B[4], numbered by
    step. The MLIR-AIE reference fixes m and varies n, so steps 1 to 4 run
    along the first row, and B[1] is used at steps 1, 5, 9, 13, 17, and 21.
    ATB-WS and ATB-PR fix n and vary m, so steps 1 to 6 run down the first
    column and all use B[1]. Bottom: how one array column loads B[1] under
    each schedule. DRAM holds A, M by K, 4,608 by 3,072, and B, K by N,
    3,072 by 3,072. Each repeat multiplies the next A block by all of B[1],
    which is 3,072 divided by 128, or 24 weight tiles of 128 by 96. A moves from
    DRAM to the memory tile in 192 by 128 pieces. In
    ATB-WS all 24 tiles of B[1] pass through the memory tile at every repeat
    and none stay, so repeating for A[1] to A[6] loads 144 tiles. In ATB-PR 20 tiles are
    loaded once and stay, and 4 pass through at each repeat, so the repeats
    load 44 tiles. MTs 0 to 3 are shown; MTs 4 to 7 keep 22.}
\end{figure}

A large GEMM is computed in blocks of tokens, and without weight reuse
the NPU fetches the same weights for every block. For example, the FFN
expansion in a FLUX.2-klein-4B single-stream
block~\cite{flux2kleinmodel} processes 4,608 tokens in six blocks, so
its 60.75\,MiB weight matrix is fetched six times, for 364.50\,MiB of
reads. ATB, the design of Wang et
al.~\cite{wang2025can}, sizes the input and output buffers within a CT
separately, but its reference implementation still reloads the weights
for every token block. To reduce these repeated reads, we propose
partial weight residency (ATB-PR). It retains the computation within
each CT but changes the order in which the array computes output blocks,
so that the MTs can keep part of the weights across token blocks
(Figure~\ref{fig:atb-loop-order}).

\paragraph{Reorder the loops.}
For $C=AB$, let $A$ hold $M$ tokens with $K$ features each, and let $B$
hold the $K\times N$ weights. We split $A$ into token blocks $A[m]$ of
768 rows and $B$ into weight panels $B[n]$ of 768 output channels. The
array multiplies one token block by one weight panel at a time. The
reference implementation~\cite{mliraieatbconfig2} multiplies a token
block by every panel before moving to the next token block, so it loads
every panel again for each token block. We swap the two loops: all token
blocks are multiplied by one panel before the array moves to the next
panel. In the FLUX.2 query projection, which has six token blocks and
four panels, the six uses of $B[1]$ move from steps 1, 5, 9, 13, 17, and
21 to steps 1--6 (Figure~\ref{fig:atb-loop-order}, top). Because these
uses are now consecutive, weights that stay on chip can be reused
without another DRAM read.

\paragraph{Keep most weight tiles in the MTs.}
Each of the eight array columns computes 96 of the panel's 768 output
channels, so its MT needs only a $K\times96$ strip of the panel. The MT
receives this strip as $128\times96$ weight tiles and multicasts each
tile to the four CTs in its column. Within a CT, we keep the
$192\times128\times96$ tile of Config.~2~\cite{wang2025can}, which
applies each weight tile to six $32\times128$ activation slices in turn
(asymmetry ratio $\rho=192/32=6$).

The QKV projections and the FFN expansion all have $K=3072$, which gives
$3072/128=24$ weight tiles per strip. In \texttt{bfp16ebs8}, which
stores eight BFP16 values in 9 bytes, a tile takes 13.5\,KiB and the
strip 324\,KiB. An MT has 512\,KiB, but MTs 0--3 also buffer activations
(108\,KiB) and CT outputs (81\,KiB), so the full strip does not fit.
ATB-PR therefore keeps 20 tiles in each of these MTs and streams the
other four through two alternating single-tile buffers
(Figure~\ref{fig:atb-residency}, bottom). The number of streamed tiles
must be even so that every token block starts with the same buffer,
which makes 20 the most that fits. MTs 4--7 do not buffer activations,
so they keep 22 tiles and stream two. We split the resident tiles into
four separately synchronized chunks, so the CTs can start on the first
chunk while DMA fills the others.

The saving follows from counting tile loads for one column and one
panel. Let $R=M/768$ be the number of token blocks, $T=K/128$ the tiles
per strip, and $r$ the resident tiles. The first token block loads all
$T$ tiles. Each later one loads $T$ tiles if all weights are streamed
(ATB-WS, below), but only $T-r$ with ATB-PR:
\begin{equation}
  \label{eq:atb-weight-reads}
  F_{\mathrm{WS}}=RT,\qquad
  F_{\mathrm{PR}}=T+(R-1)(T-r).
\end{equation}
With $R=6$ and $T=24$, streaming loads 144 tiles per column. ATB-PR
loads $24+5\times4=44$ in columns 0--3 and $24+5\times2=34$ in columns
4--7. Across all eight columns, loads fall from 1,152 to 312 tiles per
panel, a $72.9\%$ reduction.

\paragraph{When the weights do not fit (ATB-WS)}
The joint output projection has $K=12{,}288$, so each strip has 96 tiles
(1,296\,KiB), and only a small fraction could stay in an MT. Here we use
weight streaming (ATB-WS). It follows the same loop order but loads the
whole panel for every token block, through two alternating four-tile
buffers (108\,KiB per MT), so its weight traffic matches that of the
reference implementation. We also use ATB-WS for the double-stream FFN
down projection ($K=9216$) and for the 512-token text stream in
double-stream blocks, which fills only one token block and so has no
weights to reuse. Counting the streamed joint output, we estimate that
weight reads across all five GEMMs of a single-stream block at $M=4608$
fall from 789.75 to 391.08\,MiB ($50.5\%$). Section~\ref{sec:gemm_evaluation}
evaluates the effect of weight residency and chunking on throughput.

\input{sections/attention-section}

\begin{figure*}[t]
  \centering
  \input{all_figs/flowcnn_fused.tex}
  \caption{FlowCNN with one output panel (128 output channels). In column
  $c$, the memory tile holds activation slab $A_c$, and each CT runs the
  fused FLUX.2 kernel on it with weights~$B_0$. Bottom left: activations and
  weights of the eight columns for different output channel counts.}
  \Description{Memory tile 3 broadcasts weights B_0, 1,152 by 128, to all 32
  compute tiles. Activations A, 1,024 by 1,024 by 128 with a zero row above
  and below, enter through eight shim tiles. Memory tile c holds slab A_c of
  six input rows in one of two alternating buffers. Each of the four compute
  tiles in column c reads three consecutive rows, one per k_h. It applies the
  GN affine step and SiLU to a 66 by 64 row, selects pixels at horizontal
  offsets 0, 1, and 2, packs them into BFP16, and multiplies the two halves
  A_L and A_R by the same weight tile to update Z_L and Z_R. Memory tile c
  gathers the results, which leave through eight shim tiles. A table shows the
  eight columns: one weight panel and separate activations per column for 96 or
  128 output channels (32 lanes), two panels with activations shared by pairs
  of columns for 192 or 256 (16 lanes), and four panels with activations
  shared by groups of four for 384 or 512 (8 lanes).}
  \label{fig:flowcnn}
\end{figure*}

\subsection{FlowCNN: VAE Acceleration}
\label{sec:flowcnn}

Direct sliding-window convolution is slow on the NPU. The common
alternative rearranges input patches into matrix rows (im2row) and
computes the convolution as a GEMM, but the rearranged matrix is large.
For a $3{\times}3$ kernel, a $1024{\times}1024$ feature map with 128
channels grows from 256\,MiB to 2.25\,GiB in BF16. Running im2row on the
CPU and GEMM on the NPU therefore spends substantial time copying and
transferring this matrix (Section~\ref{sec:vae_evaluation}).

FlowCNN performs im2row inside the NPU pipeline, so the full matrix is
never stored in external memory. It can also fuse the GN affine step,
SiLU, and bias addition with the GEMM. We use it for VAE decoding in all
evaluated models and for VAE encoding in FLUX.2-klein-4B editing. A
$1{\times}1$ convolution needs no im2row and runs directly as a GEMM.

\par\ifdim\dimexpr\pagegoal-\pagetotal\relax<4\baselineskip \newpage\fi
\subsubsection{Dataflow Design}
\label{sec:flowcnn_dataflow}

\paragraph{Activation staging.}
Figure~\ref{fig:flowcnn} shows a stride-1 $3{\times}3$
convolution with 64-channel input blocks and a 128-channel output panel.
BF16 activations and BFP16 weights enter through the STs. The four CT
rows compute four consecutive output rows, $y, \ldots, y+3$, which
together need only six input rows, $y-1, \ldots, y+4$, compared with
twelve for four independent three-row windows. A shared MT slab of
$6{\times}66{\times}64$ elements holds these rows for one input block,
covering 64 output positions along the width plus one halo position on
each side. Double buffering overlaps staging of the next block with
computation.

\paragraph{Spatial and output-channel mapping.}
The array splits the output channels into
$P=C_{\mathrm{out}}/C_{\mathrm{panel}}$ panels, where
$C_{\mathrm{panel}}$ is 96 or 128 (Figure~\ref{fig:flowcnn}, bottom left).
For $P\in\{1,2,4\}$, the eight CT columns form $G=8/P$ groups of $P$
columns. All columns in group $g$ share activation block $A_g$, and
column $p$ of each group computes output panel $p$ with weights $B_p$,
which are broadcast to all CTs assigned to that panel. With four CT rows,
the array computes $4G=32/P$ output rows in parallel, which we call
spatial lanes. For example, 256 output channels with
$C_{\mathrm{panel}}=128$ give two panels, four groups, and 16 lanes.

\subsubsection{Compute-Tile Kernel Design}
\label{sec:flowcnn_kernel}

Each invocation of the FLUX.2 kernel (Figure~\ref{fig:flowcnn}, right)
produces a $64{\times}128$ output tile spanning 64 spatial positions and
128 output channels. The channels-last (NHWC) layout keeps each
64-channel input block contiguous for padding and GEMM.

\paragraph{Fused preprocessing.}
When fusion is enabled, the CT applies the GN affine step and SiLU in
place before im2row. For each sample, the CPU computes the mean $\mu_g$
and variance $\sigma_g^2$ of each channel group $g$. With the learned
scale $\gamma_j$ and shift $\beta_j$ of channel $j$, these statistics
define the runtime coefficients
\begin{equation}
\label{eq:gn_coeff}
s_j = \frac{\gamma_j}{\sqrt{\sigma_{g(j)}^2 + \epsilon}}, \qquad
t_j = \beta_j - s_j \mu_{g(j)},
\end{equation}
where $g(j)$ is the group containing channel $j$ and $\epsilon$ is a small
constant for numerical stability. The CT evaluates both steps together
using $\tanh$:
\begin{equation}
\label{eq:gn_silu}
\begin{aligned}
  h_j &= \frac{s_j x_j + t_j}{2}, \\
  \widetilde{x}_j &= h_j\left[1 + \tanh(h_j)\right]
                   = \mathrm{SiLU}(s_j x_j + t_j).
\end{aligned}
\end{equation}
Each staged value is transformed once and reused across overlapping
horizontal windows. Padding bypasses this step because it must stay zero,
whereas $\mathrm{SiLU}(t_j)$ is generally nonzero.

\paragraph{Local im2row, GEMM, and accumulation.}
The output accumulators start from the convolution bias. For each filter
tap $(k_h, k_w)$ and input-channel block $q$, the CT builds the
activation tile in two $32{\times}64$ halves. It packs each half into
BFP16 and multiplies it by the $64{\times}128$ weight tile before
building the next, so both halves share one scratch buffer and one copy
of the weights. The accumulators compute
\begin{equation}
\label{eq:conv_accum}
Z = \mathbf{1} b^{\mathsf{T}}
  + \sum_{k_h=0}^{2} \sum_{k_w=0}^{2} \sum_{q=0}^{C_{\mathrm{in}}/64 - 1}
    A_{k_h,k_w,q} B_{k_h,k_w,q},
\end{equation}
where $A_{k_h,k_w,q} \in \mathbb{R}^{64\times64}$ stacks the two
activation halves, $B_{k_h,k_w,q} \in \mathbb{R}^{64\times128}$ is the
weight tile, and $b \in \mathbb{R}^{128}$ is the bias. The column's MT
gathers the results of its four CTs, and the STs write them to the BF16
NHWC output tensor.

\input{sections/runtime-section}

%% file: all_figs/atb_loop_order.tex
\begin{tikzpicture}[x=1pt,y=-1pt,every node/.style={lbl},
  sm/.style={font=\rmfamily\fontsize{6.8}{8}\selectfont},
  cell/.style={line width=0.6pt},
  kept/.style={draw=yB,fill=yB!75,line width=0.5pt,rounded corners=0.6pt},
  strm/.style={draw=yB,fill=yF,line width=0.7pt,rounded corners=0.6pt},
  flowA/.style={wireA,draw=gB},
  flowB/.style={wireA,draw=yB}]
\colorlet{sub}{ink}
\path[use as bounding box] (0,-2) rectangle (240,341);
\panel{1}{8}{116}{134}{MLIR-AIE reference}
\panel{122}{8}{239}{134}{ATB-WS / ATB-PR}
\node at (58,22) {\note{fix $m$, vary $n$}};
\node at (180,22) {\note{fix $n$, vary $m$}};
\foreach \j in {0,...,3} {
  \pgfmathtruncatemacro{\n}{\j+1}
  \node[text=yT] at ({32+23*\j},33) {$B[\n]$};
  \node[text=yT] at ({158+22*\j},33) {$B[\n]$};}
\foreach \i in {0,...,5} {
  \pgfmathtruncatemacro{\m}{\i+1}
  \node[text=gT] at (12,{46+14*\i}) {$A[\m]$};
  \node[text=gT] at (133,{46+14*\i}) {$A[\m]$};
  \foreach \j in {0,...,3} {
    \pgfmathtruncatemacro{\l}{4*\i+\j+1}
    \pgfmathtruncatemacro{\r}{6*\j+\i+1}
    \ifnum\i=0
      \draw[cb,fill=bB!32,rounded corners=2.5pt] ({22+23*\j},{40+14*\i}) rectangle ++(20,12);
    \else
      \draw[cn,line width=0.6pt,rounded corners=2.5pt] ({22+23*\j},{40+14*\i}) rectangle ++(20,12);
    \fi
    \node at ({32+23*\j},{46+14*\i}) {\l};
    \ifnum\j=0
      \draw[cb,fill=bB!32,rounded corners=2.5pt] ({148+22*\j},{40+14*\i}) rectangle ++(20,12);
    \else
      \draw[cn,line width=0.6pt,rounded corners=2.5pt] ({148+22*\j},{40+14*\i}) rectangle ++(20,12);
    \fi
    \node at ({158+22*\j},{46+14*\i}) {\r};
  }}
\draw[wireA] (22,128) -- (110,128);
\draw[wireA] (144,40) -- (144,122);
\panel{1}{144}{239}{340}{Loading $B[1]$ in one column}
\edgenote{232}{144}{MTs 0--3 shown; MTs 4--7 keep 22}
\draw[cn,fill=nF] (6,155) rectangle (234,205);
\node at (20.5,170) {\bfseries DRAM};
\node[sm] at (84,161.5) {$M\times K=4{,}608\times3{,}072$};
\node[sm] at (185,161.5) {$K\times N=3{,}072\times3{,}072$};
\foreach \i in {1,...,6} {
  \draw[cell,draw=gB,fill=gF] ({20+16*\i},168) rectangle ++(16,12);
  \node[sm] at ({28+16*\i},174) {$A[\i]$};}
\foreach \j/\f in {1/yB!75,2/yF,3/yF,4/yF} {
  \draw[cell,draw=yB,fill=\f] ({119+22*\j},168) rectangle ++(22,12);
  \node[sm] at ({130+22*\j},174) {$B[\j]$};}
\node[sm] at (120,188.5) {Each repeat multiplies $A[m]$ by all of $B[1]$: $3{,}072\div\mathbf{128}=\mathbf{24}$ weight tiles};
\draw[kept] (57,194.5) rectangle ++(5,7);
\node[sm,anchor=west] at (65,198) {$=$ one weight tile, $\mathbf{128}\times96$ values of $B$};
\begin{scope}[yshift=-20pt]
\foreach \x/\who/\t/\q in {6/ATB-WS/46.5/44, 125/ATB-PR/162/162} {
  \draw[cn,fill=nF] (\x,213) rectangle ({\x+109},265);
  \node[draw=nB,fill=white,line width=0.9pt,rounded corners=3pt,inner xsep=3pt,
    inner ysep=2pt] at (\t,213) {\bfseries \who\ MT};
  \node[sm,text=sub] at (\q,259) {memory tile};
  \draw[flowA] ({\x+8},185) -- ({\x+8},224);
  \node[sm,anchor=west,align=left] at ({\x+11},195) {$A[m]$\\$192\times\mathbf{128}$};
  \draw[cg,line width=0.8pt] ({\x+2},224) rectangle ({\x+34},247);
  \node[sm] at ({\x+18},235.5) {$A[m]$\\buffer};
  \draw[flowA] ({\x+8},247) -- ({\x+8},276);
  \draw[cn,fill=nF] (\x,276) rectangle ({\x+109},295);
  \foreach \i in {0,...,3} {
    \draw[cn,line width=0.7pt] ({\x+4+26*\i},279) rectangle ++(23,13);
    \node at ({\x+15.5+26*\i},285.5) {CT};}}
\draw[flowB] (79,185) -- (79,230);
\node[sm,anchor=west,align=left] at (82,195) {24 each\\repeat};
\foreach \k in {0,...,3} {
  \draw[strm] ({54+6*\k},231) rectangle ++(5,7);
  \draw[strm] ({80.5+6*\k},231) rectangle ++(5,7);}
\node[sm] at (79,249) {\bfseries 24 pass, none stay};
\draw[flowB] (79,254) -- (79,276);
\node[sm] at (60.5,307.5) {Repeat for $A[1]$--$A[6]$:\\$6\times24=\mathbf{144}$ weight tiles loaded};
\draw[flowB] (190.5,185) -- (190.5,222);
\node[sm,anchor=east,align=right] at (187.5,195) {20\\once};
\draw[flowB] (209,185) -- (209,230);
\node[sm,anchor=west,align=left] at (212,195) {4 each\\repeat};
\foreach \k in {0,...,4} \foreach \r in {0,...,3}
  \draw[kept] ({164+6*\k},{222+5.7*\r}) rectangle ++(5,4.7);
\foreach \k in {0,1} \draw[strm] ({203.5+6*\k},231) rectangle ++(5,7);
\node[sm] at (178.5,250) {\bfseries 20 stay};
\node[sm] at (214,250) {\bfseries 4 pass};
\draw[flowB] (190.5,255) -- (190.5,276);
\draw[flowB] (209,255) -- (209,276);
\node[sm] at (179.5,307.5) {Repeat for $A[1]$--$A[6]$:\\$24+5\times4=\mathbf{44}$ weight tiles loaded};
\end{scope}
\end{tikzpicture}%

%% file: sections/attention-section.tex
\begin{figure}[t]
  \centering
  \input{all_figs/chunkattn_fused.tex}
  \caption{ChunkAttn. Top: query assignment and K/V multicast for one
    4,608-token head. Middle: the kernel on one CT. Bottom: latency after
    each cumulative optimization \mbox{(a--d)} for 24 heads with 4,608
    queries and 4,224 keys per head.}
  \label{fig:chunkattn}
  \Description{Top: DRAM holds 4,608 queries in three groups of 1,536, and
  4,608 keys and values in 72 chunks. For one group, each of the eight memory
  tiles receives 192 queries and sends 48 to each of its four compute tiles.
  Memory tile 0 also receives the K/V chunks and multicasts each one to all 32
  compute tiles. Middle: for one K/V chunk, the CT multiplies 48 by 128 queries
  by 64 by 128 keys to get 48 by 64 scores, applies softmax, and multiplies
  the 48 by 64 weights by 64 by 128 values. The maximum m, normalizer l and
  output Y stay on the CT. Old l and Y are rescaled by alpha before the new
  sums are added. After chunk 72 the CT outputs Y divided by l. Bottom: bars
  show 18.34 ms per call for the original kernel, then 18.15 after separating
  output rescaling, 15.01 after tiling softmax and unrolling PV, 14.23 after
  tuning QK scaling and unrolling, and 13.8 after simplifying PV pointer
  updates. Letters a to d mark the steps they change.}
\end{figure}

\subsubsection{ChunkAttn for Attention Operations}
\label{sec:chunkattn}

Joint attention compares every query with every key. For a
$1024\times1024$ output, each of the 24 heads in FLUX.2-klein-4B has
4,608 queries and 4,608 keys, so a full BF16 score matrix takes
40.5\,MiB per head. Adding a reference image of the same size raises
both counts to 8,704 and the matrix to 144.5\,MiB. ChunkAttn never
stores this matrix. It splits the queries across the 32 CTs, multicasts
the keys and values to all of them in chunks
(Figure~\ref{fig:chunkattn}, top), and updates the softmax in
local memory after each chunk (Figure~\ref{fig:chunkattn}, middle). It
also masks padded keys, so one kernel supports different token lengths.
We use it for
denoiser attention in all three models and in FLUX.2 editing.

\paragraph{Split the queries and share the keys and values.}
The array processes one attention head at a time, in groups of 1,536
queries. The queries are split, so each of the 32 CTs gets 48 of them.
The keys and values (K/V) are shared. MT~0 reads them from DRAM in
64-row chunks, two at a time, and multicasts each chunk to all 32 CTs,
so one read serves the whole group. Each CT computes the complete output
for its own queries, and no results are combined across CTs. A
4,608-token head has three groups, each using all 72 chunks.

\paragraph{Compute each chunk in matrix tiles.}
The bottleneck of attention is computing two matrix products:
$QK^{\mathsf T}$ for the scores and $PV$ for the output, where $P$ holds
the softmax weights. Off-chip transfers are not the limit: a
$1024\times1024$ generation call moves about 133\,MiB in 14.0\,ms
(Table~\ref{tab:runtime_breakdown}), or 10\,GB/s on average, well below
the roughly 65\,GB/s of DRAM bandwidth~\cite{wang2025can}. Both products
are GEMMs, so we build on our GEMM design and, as in General GEMM, use
BFP16 inputs and BF16 outputs. We therefore choose BFP16, not BF16,
for all of $Q$, $K$, and $V$ to use the CT's efficient BFP16 matrix instructions. The host packs $Q$, $K$, and $V$,
and the CT packs $P$.

For each chunk, a CT multiplies its $48\times128$ queries $Q_i$ by the
$64\times128$ keys $K_j$ to get the scores
$S_{ij}=Q_iK_j^{\mathsf T}/\sqrt{128}$, applies softmax to get the
weights $P_{ij}$, and adds their product with the $64\times128$ values
$V_j$ to a running output $Y$
(Figure~\ref{fig:chunkattn}, middle). The score and weight buffers
(6\,KiB each) and $Y$ (12\,KiB) have fixed sizes.

We optimize these operations in four ways, marked a--d in
Figure~\ref{fig:chunkattn}. (a)~We rescale $Y$ in a separate
loop, so the $P_{ij}V_j$ loop only accumulates. (b)~We run softmax,
including masking, row maxima, and exponentials, directly on the
$8\times8$ tiles that both matrix products use, which avoids converting
between tiles and rows. We also fully unroll the $P_{ij}V_j$ reduction
to remove its loop overhead. (c)~We unroll the $Q_iK_j^{\mathsf T}$
reduction by four to cut loop overhead, and scale each score tile before
storing it to avoid a second pass over the scores. (d)~We simplify the
pointer updates in the $P_{ij}V_j$ loop to reduce address computation.

\paragraph{Update the softmax after each chunk.}
Softmax normalizes over all keys, but a CT sees only one chunk at a
time. Following online softmax~\cite{milakov2018online} and
FlashAttention-2~\cite{dao2023flashattention2}, the CT keeps three
running values per query: the largest score so far $m$, the sum of the
weights $\ell$, and the weighted sum of the value vectors $y$ (one row
of $Y$). They start at $m=-\infty$, $\ell=0$, and $y=0$. For a query
with scores $s_k$ and value vectors $v_k$, let $J$ be the valid keys in
the current chunk. If $J$ is empty, nothing changes. Otherwise, the CT
computes
\begin{equation}
\label{eq:online_softmax}
\begin{aligned}
m' &= \max\!\left(m,\max_{k\in J}s_k\right), & \alpha &= e^{m-m'},\\
p_k &= e^{s_k-m'}, & \ell' &= \alpha\ell+\sum_{k\in J} p_k,\\
y' &= \alpha y+\sum_{k\in J}p_k v_k. &&
\end{aligned}
\end{equation}
The new weights $p_k$ form one row of $P_{ij}$, with zeros at masked
positions. When a chunk raises the maximum, $\alpha$ scales down the
earlier sums so that old and new weights are relative to the same
maximum. After the last chunk,
the CT outputs $y/\ell$. It stores $m$ and $Y$ in BF16 and $\ell$ in
FP32.

\paragraph{Mask padded keys to support different token lengths.}
The number of tokens changes with the prompt, the output size, and the
reference image, but the kernel always reads K/V in pairs of 64-row
chunks. The host therefore pads the keys and values at the end to a
multiple of 128 rows and passes the number of valid keys, $L_k$, to the
CTs as a runtime parameter. In each chunk, the CT keeps only the keys
whose zero-based index is below $L_k$. Masked keys are left out of the
row maximum and get zero weight, so they do not affect the output. For
example, a FLUX.2-klein-4B edit with a $1344\times768$ reference has
8,640 tokens. ChunkAttn reads 8,704 K/V rows and masks the last 64. The
same compiled kernel thus handles different token lengths. The host
changes only the runtime parameters and DMA transfers
(Section~\ref{sec:runtime-shapes}).

%% file: all_figs/chunkattn_fused.tex
\begin{tikzpicture}[x=1pt,y=-1pt,every node/.style={lbl},
  sm/.style={font=\rmfamily\fontsize{6.8}{8}\selectfont},
  cell/.style={line width=0.6pt},
  qry/.style={cell,draw=gB,fill=gB!45,rounded corners=1.5pt},
  kv/.style={cell,draw=yB,fill=yB!75,rounded corners=1.5pt},
  flowA/.style={wireA,draw=gB},
  flowB/.style={wireA,draw=yB},
  ctframe/.style={draw=ink!75,line width=1.1pt}]
\colorlet{sub}{ink}
\path[use as bounding box] (0,-1) rectangle (240,242);
\draw[cn,fill=nF] (1,0) rectangle (239,28);
\node at (17,18) {\bfseries DRAM};
\node[sm] at (82,6.8) {$Q$: 3 query groups};
\node[sm] at (187,6.8) {$K$, $V$: 72 chunks};
\foreach \g/\f in {0/gB!45,1/gF,2/gF} {
  \draw[cell,draw=gB,fill=\f] ({34+32*\g},12.5) rectangle ++(32,11.5);
  \node[sm] at ({50+32*\g},18.3) {1,536};}
\foreach \j/\t/\f in {0/1/yB!75,1/2/yF,2/{$\cdots$}/yF,3/72/yF} {
  \draw[cell,draw=yB,fill=\f] ({142+22.5*\j},12.5) rectangle ++(22.5,11.5);
  \node[sm] at ({153.2+22.5*\j},18.3) {\t};}
\foreach \x/\c in {1/0, 60/1, 119/2, 187/7} {
  \draw[cn,fill=nF] (\x,38) rectangle ++(52,24);
  \node at ({\x+26},44) {\bfseries MT \c};
  \draw[qry] ({\x+3},49.5) rectangle ++(22,9.8);
  \node[sm] at ({\x+14},54.4) {192};
  \draw[cn,fill=nF] (\x,76) rectangle ++(52,22);
  \node[sm] at ({\x+26},81) {\bfseries 4 CTs};
  \foreach \k in {0,...,3} {
    \draw[qry] ({\x+3+11.8*\k},86) rectangle ++(10.6,9.4);
    \node[sm] at ({\x+8.3+11.8*\k},90.7) {48};}
  \draw[flowA] ({\x+14},28) -- ({\x+14},38);
  \draw[flowA] ({\x+14},62) -- ({\x+14},76);}
\draw[kv] (29,49.5) rectangle ++(21,9.8); \node[sm] at (39.5,54.4) {K/V};
\node[font=\fontsize{6}{7}\selectfont] at (179,50) {$\cdots$};
\node[font=\fontsize{6}{7}\selectfont] at (179,87) {$\cdots$};
\draw[flowB] (39.5,28) -- (39.5,38);
\draw[yB,line width=1pt] (39.5,59.3) -- (39.5,68) -- (225.5,68);
\foreach \x in {39.5,98.5,157.5,225.5} \draw[flowB] (\x,68) -- (\x,76);
\fill[ink!14] (63.5,95.4) -- (73.1,95.4) -- (164,116) -- (6,116) -- cycle;
\draw[ctframe,rounded corners=1.5pt] (63,86) rectangle ++(10.6,9.4);
\begin{scope}[shift={(0,4)}]
\draw[ctframe,fill=white,rounded corners=7pt] (1,112) rectangle (239,211);
\node[anchor=west,draw=ink!75,fill=white,line width=0.9pt,rounded corners=3.5pt,
  inner xsep=4.5pt,inner ysep=2.2pt,font=\rmfamily\bfseries\fontsize{7.5}{8.8}\selectfont]
  at (9,112) {One CT, one K/V chunk};
\edgenote{231}{112}{repeat for 72 chunks}
\draw[cg,rounded corners=2.5pt] (7,122) rectangle (43,133);  \node[sm] at (25,127.5) {$Q_i$ $48{\times}128$};
\draw[cy,rounded corners=2.5pt] (46,122) rectangle (82,133); \node[sm] at (64,127.5) {$K_j$ $64{\times}128$};
\draw[cy,rounded corners=2.5pt] (171,122) rectangle (207,133); \node[sm] at (189,127.5) {$V_j$ $64{\times}128$};
\foreach \x/\w/\t/\f/\s in {
    7/75/{1. Scores}/{$S_{ij}=Q_iK_j^{\mathsf T}/\sqrt{128}$}/{48\times64},
    91/62/{2. Softmax}/{$P_{ij}=e^{S_{ij}-m'}$}/{48\times64},
    162/71/{3. Weighted sum}/{$P_{ij}V_j$}/{48\times128}} {
  \draw[cn] (\x,142) rectangle ++(\w,31);
  \node at ({\x+\w/2},149.3) {\bfseries \t};
  \node[sm] at ({\x+\w/2},158.8) {\f};
  \node[sm,text=sub] at ({\x+\w/2},168) {$\s$};}
\draw[flowA] (25,133) -- (25,142);
\draw[flowB] (64,133) -- (64,142);
\draw[flowB] (189,133) -- (189,142);
\draw[wireA] (82,158) -- (91,158);
\draw[wireA] (153,158) -- (162,158);
\draw[cb] (91,185) rectangle (233,206);
\node at (162,191) {\bfseries Stays on the CT: $m$, $\ell$, $Y$};
\node[sm] at (162,200) {rescale old $\ell$, $Y$ by $\alpha$, then add the new sums};
\draw[wireA] (99,185) -- (99,173);  \node[sm,anchor=west] at (102,179) {old $m$};
\draw[wireA] (127,173) -- (127,185);  \node[sm,anchor=west] at (130,179) {$m'$, $\alpha$, $\sum P_{ij}$};
\draw[wireA] (197.5,173) -- (197.5,185); \node[sm,anchor=west] at (200.5,179) {$P_{ij}V_j$};
\draw[cn] (7,185) rectangle (77,206);
\node[sm] at (42,195.5) {After chunk 72:\\output $Y/\ell$};
\draw[wireA,draw=bB] (91,195.5) -- (77,195.5);
\newcommand{\opt}[3]{\draw[fill=bT,draw=white,line width=0.7pt] (#1,#2) circle (4.8);
  \node[text=white,font=\rmfamily\bfseries\fontsize{6.8}{8}\selectfont] at (#1,#2) {#3};}
\opt{77}{139.5}{c} \opt{148}{139.5}{b} \opt{217}{139.5}{b} \opt{228}{139.5}{d} \opt{228}{184}{a}
\node[anchor=west,align=left] at (3,226.5) {\textbf{Latency}\\[0.5pt]{\fontsize{6.8}{8}\selectfont ms per call}};
\node[sm] at (60,221) {Original};
\foreach \i/\t/\v/\b in {
    0/{}/18.34/18.34, 1/a/18.15/18.15, 2/b/15.01/15.01, 3/c/14.23/14.23,
    4/d/13.8/{\textbf{13.8}}} {
  \pgfmathsetmacro{\x}{43+40*\i}
  \fill[bB!18,rounded corners=1.2pt] (\x,227) rectangle ({\x+1.9*18.34},237);
  \fill[bB!80,rounded corners=1.2pt] (\x,227) rectangle ({\x+1.9*\v},237);
  \node[sm] at ({\x+13.5},232) {\b};
  \ifnum\i>0 \opt{\x+13.5}{220.5}{\t}\fi}
\end{scope}
\end{tikzpicture}%

%% file: all_figs/flowcnn_fused.tex
\begingroup
\definecolor{fdInk}{HTML}{1F2A33}%
\definecolor{fdA}{HTML}{85BF37}%
\definecolor{fdAfill}{HTML}{F3FAE8}%
\definecolor{fdB}{HTML}{D6AE33}%
\definecolor{fdBfill}{HTML}{FDF6DE}%
\definecolor{fdC}{HTML}{69A4E6}%
\definecolor{fdCfill}{HTML}{EDF5FE}%
\definecolor{fdP}{HTML}{E28D98}%
\definecolor{fdPfill}{HTML}{FDECEE}%
\definecolor{fdGray}{HTML}{A7AEB6}%
\definecolor{fdGfill}{HTML}{F7F8FA}%
\begin{tikzpicture}[x=1pt,y=-1pt,
  every node/.style={inner sep=0pt,align=center,text=fdInk,
    font=\rmfamily\fontsize{7.5}{8.8}\selectfont},
  flow/.style={line width=0.9pt,-{Stealth[length=4.5pt,width=3.8pt]}}]
\newcommand{\fdbox}[7]{%
  \filldraw[draw=#5,fill=#6,line width=1pt,rounded corners=3pt] ({#1},{#2}) rectangle ({#3},{#4});
  \node at ($({#1},{#2})!0.5!({#3},{#4})$) {#7};}

\newcommand{\fdcube}[4]{%
  \filldraw[draw=#3,fill=#4,line width=0.8pt] ({#1},{#2}) rectangle ++(34,25);
  \filldraw[draw=#3,fill=#3!12,line width=0.8pt] ({#1},{#2}) -- ++(12,-8) -- ++(34,0) -- ++(-12,8) -- cycle;
  \filldraw[draw=#3,fill=#3!45,line width=0.8pt] ({#1+34},{#2}) -- ++(12,-8) -- ++(0,25) -- ++(-12,8) -- cycle;
  \foreach \k in {1,2,3} {
    \draw[#3,line width=0.3pt] ({#1+8.5*\k},{#2+25}) -- ++(0,-25) -- ++(12,-8);
    \draw[#3,line width=0.3pt] ({#1},{#2+6.25*\k}) -- ++(34,0) -- ++(12,-8);
    \draw[#3,line width=0.3pt] ({#1+3*\k},{#2-2*\k}) -- ++(34,0) -- ++(0,25);}
  \node[fdsm] at ({#1-6},{#2+12.5}) {$H$};
  \node[fdsm] at ({#1+17},{#2+30.5}) {$W$};
  \node[fdsm] at ({#1+46},{#2+24}) {$C$};}
\tikzset{colframe/.style={draw=fdInk!75,line width=1.1pt},
  zoom/.style={draw=fdInk!75,line width=1.1pt,dashed,-{Stealth[length=5pt,width=4.4pt]}},
  fdsm/.style={font=\rmfamily\fontsize{6.8}{8}\selectfont},
  fdtab/.style={draw=panelline,fill=white,line width=0.9pt,rounded corners=3.5pt,
    inner xsep=4.5pt,inner ysep=2.4pt,font=\rmfamily\bfseries\fontsize{7.5}{8.8}\selectfont}}

\colorlet{sub}{fdInk}
\path[use as bounding box] (0,-1) rectangle (506,333);
\node at (48,3) {\textbf{$B_0$: weights} (BFP16)};
\node[fdsm] at (48,12.5) {128 output channels};
\foreach \g in {0,1,2} {
  \foreach \w in {0,1,2} {
    \pgfmathtruncatemacro{\sh}{30+25*mod(\g,2)}
    \filldraw[draw=fdB,fill=fdB!\sh,line width=0.4pt] (20,{18+15*\g+5*\w}) rectangle ++(56,5);}
  \draw[fdB,line width=0.9pt] (20,{18+15*\g}) rectangle ++(56,15);
  \node[fdsm] at (7,{25.5+15*\g}) {$k_h{=}\g$};}
\foreach \c in {1,...,7} \draw[fdB,line width=0.4pt] ({20+7*\c},18) -- ++(0,45);
\node at (48,70) {\textbf{1152 $\times$ 128}};
\node[fdsm] at (48,79.5) {$9$ kernel positions $\times\,128$ inputs};
\fdbox{84}{24}{108}{57}{fdB}{fdBfill}{Shim\\tile 3}
\fdbox{121}{24}{263}{57}{fdB}{fdBfill}{\textbf{Memory tile 3}\\broadcasts $B_0$ to all 32 CTs}
\draw[flow,fdB] (76,40.5) -- (84,40.5);
\draw[flow,fdB] (108,40.5) -- (121,40.5);

\fdbox{0}{105}{76}{117}{fdGray}{white}{zero row}
\fdbox{0}{117}{76}{190}{fdA}{fdAfill}{}
\node at (38,125) {\textbf{A: activations} (BF16)};
\fdcube{16}{142}{fdA}{fdA!25}
\node at (38,182.5) {\textbf{1024 $\times$ 1024 $\times$ 128}};
\fdbox{0}{190}{76}{202}{fdGray}{white}{zero row}
\node[fdsm] at (38,210) {1026 rows with padding};
\fdbox{84}{133}{108}{174}{fdA}{fdAfill}{8\\shim\\tiles}
\draw[flow,fdA] (76,153.5) -- (84,153.5);

\draw[colframe,rounded corners=8pt] (115,76) -- (421,76) -- (421,326) -- (270,326) -- (270,224) -- (115,224) -- cycle;
\node[fdtab,draw=fdInk!75] at (281,76) {Column $c$};
\draw[flow,fdA] (108,153.5) -- (121,153.5);
\filldraw[draw=fdA,fill=white,line width=0.8pt,rounded corners=7pt] (124,95) rectangle (266,220);
\filldraw[draw=fdA,fill=white,line width=1pt,rounded corners=7pt] (121,92) rectangle (263,217);
\node[fdtab] at (192,92) {Memory tile $c$: slab $A_c$};
\node at (192,107) {6 rows $\times$ 66 pixels $\times$ 64 channels};
\foreach \lab [count=\i from 0] in {$y{-}1$,$y$,$y{+}1$,$y{+}2$,$y{+}3$,$y{+}4$}{
  \fdbox{125+22.6*\i}{115}{146+22.6*\i}{128}{fdA}{fdA!35}{\lab}}
\node at (192,210) {\note{one buffer is read, one fills}};

\filldraw[draw=fdGray,fill=fdGfill,line width=1pt,rounded corners=7pt] (296,92) rectangle (415,319);
\node[fdtab] at (355.5,92) {Inside each compute tile};
\foreach \r/\cy in {0/142,1/160,2/178,3/196}{
  \foreach \i in {0,...,5}{
    \draw[draw=fdGray!45,line width=0.4pt] ({125+22.6*\i},{\cy-7}) rectangle ++(21,14);}
  \foreach \k in {0,1,2}{
    \fdbox{125+22.6*(\r+\k)}{\cy-7}{146+22.6*(\r+\k)}{\cy+7}{fdA}{fdAfill}{}
    \node[fdsm] at ({135.5+22.6*(\r+\k)},\cy) {$k_h{=}\k$};}
  \draw[flow,fdA] ({191.2+22.6*\r},\cy) -- (276,\cy);
  \fdbox{276}{\cy-7}{298}{\cy+7}{fdGray}{white}{CT\r}}
\fdbox{304}{104}{407}{117}{fdA}{fdAfill}{$66\times64$ row}
\draw[wireA] (338,117) -- (338,126);
\fdbox{304}{126}{372}{140}{fdGray}{white}{\textbf{GN affine + SiLU}}
\fdbox{384}{126}{407}{140}{fdP}{fdPfill}{$s,\,t$}
\draw[flow,fdP,dashed] (384,133) -- (372,133);
\draw[wireA] (338,140) -- (338,155);
\node[anchor=west] at (304,148) {\textbf{im2row}};
\foreach \k/\l/\r in {0/{0--31}/{32--63},1/{1--32}/{33--64},2/{2--33}/{34--65}} {
  \node[fdsm] at (312,{161+11.5*\k}) {$k_w{=}\k$};
  \draw[cg,fill=gB!32,line width=0.8pt,rounded corners=2pt] ({325+4*\k},{156+11.5*\k}) rectangle ++(37,10);
  \draw[cg,line width=0.8pt,rounded corners=2pt] ({362+4*\k},{156+11.5*\k}) rectangle ++(37,10);
  \node[fdsm] at ({343.5+4*\k},{161+11.5*\k}) {\l};
  \node[fdsm] at ({380.5+4*\k},{161+11.5*\k}) {\r};}
\draw[wireA] (340,189) -- (340,243);
\node[anchor=west,align=left] at (304,216) {\textbf{pack to}\\\textbf{BFP16}};
\draw[cg,fill=gB!32,rounded corners=2.5pt] (304,244) rectangle (346,264);
\draw[cg,rounded corners=2.5pt] (304,264) rectangle (346,284);
\node[fdsm] at (325,254) {$A_L$ $32{\times}64$}; \node[fdsm] at (325,274) {$A_R$ $32{\times}64$};
\draw[cy] (354,199) rectangle (407,236); \node[text=yT] at (380.5,217.5) {$B_0$ tile\\$64\times128$};
\draw[cb,fill=bB!30,rounded corners=2.5pt] (354,244) rectangle (407,264);
\draw[cb,rounded corners=2.5pt] (354,264) rectangle (407,284);
\node at (380.5,254) {$Z_L$ $32{\times}128$}; \node at (380.5,274) {$Z_R$ $32{\times}128$};
\node[anchor=west,align=left] at (304,302) {\textbf{GEMM} in two passes:\\$Z_L$, then $Z_R$};
\fdbox{391}{298}{407}{311}{fdP}{fdPfill}{$b$}
\draw[flow,fdP,dashed] (399,298) -- (399,284);
\draw[flow,fdB] (263,40.5) -- (428,40.5) -- (428,217.5) -- (407,217.5);

\fdbox{436}{0}{506}{78}{fdC}{fdCfill}{}
\node at (471,8) {\textbf{C: results} (BF16)};
\fdcube{451}{26}{fdC}{fdC!25}
\node at (471,68) {\textbf{1024 $\times$ 1024 $\times$ 128}};
\fdbox{436}{138}{506}{162}{fdC}{fdCfill}{8 shim tiles}
\fdbox{436}{230}{506}{298}{fdC}{fdCfill}{\textbf{Memory tile $c$}\\gathers C}
\draw[flow,fdC] (407,264) -- (436,264);
\draw[flow,fdC] (471,230) -- (471,162);
\draw[flow,fdC] (471,138) -- (471,78);
\node[fdsm] at (471,308) {CT$r$: output row $y{+}r$};
\filldraw[draw=fdP,fill=fdPfill,line width=0.8pt,rounded corners=2pt] (433,316.5) rectangle ++(9,7);
\node[fdsm,anchor=west] at (445,320) {runtime parameter};

\node[fdsm] at (29,245) {\textbf{Output}\\\textbf{channels}};
\node[fdsm] at (253,245) {\textbf{Spatial}\\\textbf{lanes}};
\foreach \c in {0,...,7} \node[fdsm,text=sub] at ({73+22*\c},247) {$c\c$};
\foreach \y/\ch/\pt/\p/\last/\lanes in {
    254/{96 or 128}/{1 panel, as above}/1/7/32,
    281.5/{192 or 256}/{2 panels}/2/3/16,
    309/{384 or 512}/{4 panels}/4/1/8} {
  \node at (29,{\y+7}) {\bfseries \ch};
  \node[fdsm,text=sub] at (29,{\y+17}) {\pt};
  \node at (253,{\y+12}) {\bfseries \lanes};
  \foreach \g in {0,...,\last} {
    \draw[cg,fill=gB!32,line width=0.8pt,rounded corners=2pt] ({63.5+22*\p*\g},\y) rectangle ++({22*\p-3},10);
    \node[fdsm,text=gT] at ({62+22*\p*(\g+0.5)},{\y+5}) {$A_\g$};}
  \foreach \c in {0,...,7} {
    \pgfmathtruncatemacro{\q}{mod(\c,\p)}
    \pgfmathtruncatemacro{\sh}{15+25*\q}
    \filldraw[draw=yB,fill=yB!\sh,line width=0.8pt,rounded corners=2pt] ({63.5+22*\c},{\y+11.5}) rectangle ++(19,11);
    \node[fdsm] at ({73+22*\c},{\y+17}) {$B_\q$};}}
\draw[colframe,rounded corners=3pt] (172,240) rectangle (194,278.5);
\draw[zoom] (183,224) -- (183,239.5);
\end{tikzpicture}%
\endgroup

%% file: sections/runtime-section.tex
\subsection{Dataflow--Runtime Co-design}
\label{sec:runtime-shapes}

Dataflow--runtime co-design applies to every NPU operator in VigenFlow,
including GEMM, ChunkAttn, and FlowCNN. Image generation and editing
requests differ in output size, valid token count, and optional reference
image, which change the tensor shapes that these operators process. Each
compiled dataflow fixes how data is reused, while the host adapts the
runtime parameters (RTPs) and DMA schedule to each supported shape without
recompiling the device binary (Figure~\ref{fig:shape-specialization}).
General GEMM also relies on this mechanism in the text encoder, where
different input prompts produce different token lengths.
The output size determines the noisy image token grid and the VAE decoder
dimensions. Editing adds a reference image, possibly with a different
aspect ratio: the denoiser schedule uses both token grids, whereas each
VAE schedule uses its own image grid.

\subsubsection{Separation of Compilation and Execution}
\label{sec:runtime-compile}

At compile time, we fix the code on each CT, the
placement of buffers and the routes between tiles. The compiler
also emits a reference transaction containing control writes, DMA
transfers and waits. We use this transaction as a
\emph{transaction template} for each operator.

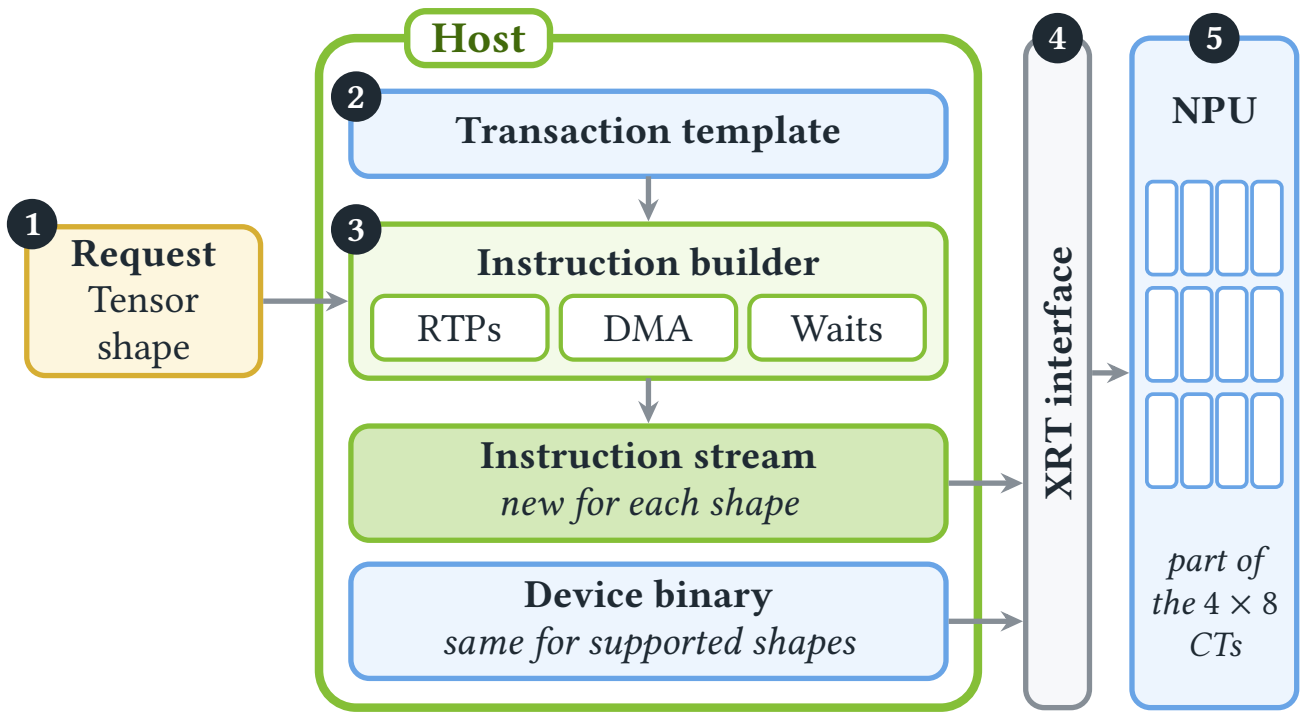
\begin{figure}[!htbp]
  \centering
  \input{all_figs/runtime_flow.tex}
  \caption{Runtime specialization: the same device binary
    runs different tensor shapes. The host reaches
    the NPU through the Xilinx Runtime (XRT).}
  \label{fig:shape-specialization}
  \Description{Five numbered steps from left to right. A request gives the host
  a tensor shape. The host calls the transaction template,
  and its instruction builder sets the RTPs, DMA transfers and waits to form
  an instruction stream that is new for each shape. The stream and the
  device binary, which is the same for supported shapes, go through the XRT
  interface to the NPU, drawn as three rows and four columns of its CT
  array.}
\end{figure}

Figure~\ref{fig:shape-specialization} shows how the host runs an
operator. (1)~A request provides the tensor shape. (2)~The host selects
a compatible device binary and the operator's transaction template.
(3)~The instruction builder sets the RTPs, DMA transfers, and waits for
this shape and combines them into one instruction stream. (4)~The host
submits the stream and the device binary to the NPU through the Xilinx
Runtime (XRT). (5)~The NPU executes the operator. The transaction
template is general: \emph{the same template is reused across supported
tensor shapes}, so the host does not need a separate precompiled
instruction stream for each shape. Between supported shapes, the
instruction stream changes, but the template and the device binary do
not.

MLIR-AIE already supports dynamic DMA descriptors and compute
parameters, including GEMM dimensions supplied at
dispatch~\cite{ironRuntimeTasks}. VigenFlow does not use this
feature, and we have not compared host build times with it. Instead, our own host builders expand the transaction templates,
which encode which data can stay on chip as the image dimensions change,
so each builder preserves the data reuse of its compiled kernel.

For large GEMMs, the constraints depend on the weight schedule. Both
ATB-PR and ATB-WS operate on $768\times768$ output blocks. ATB-PR fixes $K$ at
compilation because it reserves space for a specific set of weight
tiles. It requires at least two token blocks. ATB-WS streams the
weights and can also vary $K$ in steps of 512. The host checks tile
alignment and descriptor limits before issuing a transaction.

\subsubsection{Runtime Parameter Configuration}
\label{sec:runtime-rtps}

RTPs set the loop bounds on each CT.
For an aligned ATB-PR or ATB-WS multiplication, the host writes two counts,
$K/256$ for pairs of reduction tiles and $(M/768)(N/768)$ for
output blocks. For
example, generating a $1024\times1024$ image with FLUX.2-klein-4B uses
4,608 tokens, and adding a $1344\times768$ reference image for editing
raises this to 8,640. For the query projection ($K=N=3072$), the host
pads the 8,640 rows to $12\times768=9216$. The output
block count doubles from 24 to 48, while the reduction count
stays at 12.

\paragraph{Dynamic attention masking.}
ChunkAttn needs a separate count for valid keys. Given $h$ heads,
$L_q$ queries and $L_k$ valid keys, the host sets the three RTPs to
\begin{equation}
  \label{eq:runtime-attn}
  r_{\mathrm{attn}} =
  \left(\left\lceil L_k/128\right\rceil,\,
         L_k,\, h\left\lceil L_q/1536\right\rceil\right).
\end{equation}
The entries count K/V iterations per group (two 64-row chunks each),
valid keys, and query groups across all heads. The second entry sets the
mask of Section~\ref{sec:chunkattn}. In the 24-head FLUX.2 example,
generation uses $(36,4608,72)$ and this edit uses $(68,8640,144)$. A
$1024\times1024$ reference fills all 8,704 key slots, so compared with
this edit, only the second RTP changes.

\subsubsection{Dynamic DMA Instruction Generation}
\label{sec:runtime-dma}

RTPs alone do not determine the data transfer schedule, so the host
also generates the DMA instructions for each shape. For example,
ATB-PR GEMMs with $(M,K,N)$ equal to $(4608,3072,3072)$ and
$(3072,3072,4608)$ use the same RTPs $(12,24)$, but their output grids
have $6\times4$ and $4\times6$ blocks. The host therefore reuses each
weight panel six times in the first case and four times in the second.
For ChunkAttn, editing needs 68 K/V iterations instead of 36, so the
host extends each K/V read from 4,608 to 8,704 key slots and advances
the query and output offsets across two DMA slots, which it uses
alternately. For FlowCNN, it
derives window offsets and row strides from each feature map's height
and width, so changing only the reference size leaves the decoder
schedule unchanged. The compiled kernels stay fixed in all three cases.
The ATB-PR, ATB-WS, and FlowCNN builders check that they reproduce the compiler's
reference transaction byte for byte at its original shape, and the
ChunkAttn builder checks the RTP markers and DMA descriptors of both
slots.
Section~\ref{sec:runtime-overhead} reports the host cost of generating
these streams.

%% file: all_figs/runtime_flow.tex
\begin{tikzpicture}[x=1pt,y=-1pt,every node/.style={lbl},
  tl/.style={draw=bB,fill=white,line width=0.7pt,rounded corners=1.2pt},
  st/.style={draw=gB,fill=white,line width=0.8pt,rounded corners=2.5pt},
  act/.style={text=sub,font=\rmfamily\itshape\fontsize{6.8}{8}\selectfont},
  num/.style={circle,fill=ink,text=white,inner sep=0pt,minimum size=9.5pt,
    font=\rmfamily\bfseries\fontsize{6.8}{8}\selectfont}]
\colorlet{sub}{ink}
\path[use as bounding box] (-1,-1) rectangle (240,135);
\draw[cy] (1,43.5) rectangle (45,71.5);
\node at (23,58) {\bfseries Request\\\mdseries Tensor\\shape};
\draw[panel,draw=gB,line width=1.6pt] (56,8) rectangle (180,134);
\node[anchor=west,draw=gB,fill=white,line width=1.2pt,rounded corners=3.5pt,
  inner xsep=4.5pt,inner ysep=2.4pt,text=gT,
  font=\rmfamily\bfseries\fontsize{8.3}{9.6}\selectfont] at (72,8) {Host};
\draw[cb] (62,18) rectangle (174,34);
\node at (118,26) {\bfseries Transaction template};
\draw[cg] (62,43) rectangle (174,72);
\node at (118,50) {\bfseries Instruction builder};
\foreach \a/\t in {66/RTPs, 101.5/DMA, 137/Waits} {
  \draw[st] (\a,56.5) rectangle ({\a+33},68.5);
  \node at ({\a+16.5},62.5) {\t};}
\draw[card,draw=gB,fill=gB!35] (62,81) rectangle (174,102.5);
\node at (118,91.75) {\bfseries Instruction stream\\\mdseries\itshape new for each shape};
\draw[cb] (62,107) rectangle (174,128.5);
\node at (118,117.75) {\bfseries Device binary\\\mdseries\itshape same for supported shapes};
\draw[card,draw=wire,fill=nF] (189,8) rectangle (201,134);
\node[rotate=90] at (195,71) {\bfseries XRT interface};
\draw[cb] (209,8) rectangle (240,134);
\node at (224.5,21.5) {\bfseries NPU};
\foreach \c in {0,...,3} {
  \foreach \r in {0,...,2} {
    \draw[tl] ({211.8+6.6*\c},{35+20*\r}) rectangle ++(5.6,17.5);}}
\node[act] at (224.5,114) {part of\\the $4\times8$\\CTs};
\draw[wireA] (45.5,57.5) -- (61.5,57.5);
\draw[wireA] (118,34) -- (118,42.5);
\draw[wireA] (118,72) -- (118,80.5);
\draw[wireA] (174.5,91.75) -- (188.5,91.75);
\draw[wireA] (174.5,117.75) -- (188.5,117.75);
\draw[wireA] (201.5,71) -- (208.5,71);
\foreach \n/\x/\y in {1/2/43, 2/63/19, 3/63/44, 4/195/8, 5/224.5/8} {
  \node[num] at (\x,\y) {\n};}
\end{tikzpicture}%

%% file: sections/evaluation.tex
\section{Experimental Results}\label{sec:exp}
\subsection{Experimental Setup}
\paragraph{Models and device settings.}
We evaluate FLUX.1-schnell, FLUX.2-klein-4B, and Z-Image-Turbo on a
Ryzen AI~9 HX~PRO~370 with a Radeon~890M iGPU and an XDNA~2
NPU~\cite{amd_ryzen_ai_9_hx_pro_370}. Unless noted, we
generate $1024\times1024$ images and use a reference of the same size
for FLUX.2 editing.
We implement the NPU dataflows in MLIR-AIE using its IRON Python
interface~\cite{amd_xilinx_mliraie_2025}.

The Ryzen AI Software~1.8 demo~\cite{amd_ryzenai_sd_demo_2026}
serves as the NPU baseline for 256-token FLUX runs. Tables use
NPU (AMD) for this demo and NPU (Ours) for VigenFlow. The iGPU
runs BF16 Transformers from Diffusers~0.40 on Windows with
PyTorch~2.11.0, ROCm~7.13.0 Preview~\cite{rocm_release_notes},
and FlashAttention via AOTriton. We keep the models resident in
GPU memory with one weight allocation per model.

To measure energy, we integrate HWiNFO's \textit{Total System Power}
readings~\cite{hwinfo2024}, sampled every two seconds, over 30 images per
configuration after a five-minute cooldown. We test two Windows power
modes, best performance and best power efficiency.

Energy, image quality, and host memory come from runs separate from
the stage timings in Table~\ref{tab:e2e_latency}.

\subsection{Image Quality Evaluation}
We use Qwen2.5-VL-72B~\cite{bai2025qwen2} to score alignment and
aesthetics across seven PRISM-Bench categories~\cite{fang2025flux}.
We match prompts, sampling settings, and seeds across devices for
each model. Both FLUX models use four steps. Z-Image-Turbo uses
four steps in Table~\ref{tab:e2e_latency} and eight elsewhere.
We score the AMD NPU baseline only for FLUX.2-klein-4B, our
representative model.
In Table~\ref{tab:prism_bench}, overall scores for VigenFlow fall
0.8, 1.8, and 2.2 points below the iGPU for FLUX.1-schnell,
Z-Image-Turbo, and FLUX.2-klein-4B, respectively. The largest gap,
for FLUX.2, reflects a 4.1-point difference in aesthetics and a
0.1-point difference in alignment. Individual categories can differ
more: Z-Image-Turbo's Long Text average falls from 68.9 to 53.6, and
FLUX.1-schnell's Text Rendering average falls from 49.5 to 45.9.

\begin{table}[t]
\centering
\caption{PRISM-Bench~\cite{fang2025flux} scores evaluated by Qwen2.5-VL-72B~\cite{bai2025qwen2}. Each category score averages alignment and aesthetics. The iGPU is the reference; NPU runs use the same prompts and settings. \textbf{Bold} marks the best result per model.}
\label{tab:prism_bench}
\tablesetup
\setlength{\tabcolsep}{1.5pt}
\begin{tabular*}{\columnwidth}{@{\extracolsep{\fill}}l*{7}{w{r}{22.5pt}}@{}}
\toprule
 & \multicolumn{2}{c}{FLUX.1-schnell} & \multicolumn{2}{c}{Z-Image-Turbo} & \multicolumn{3}{c}{FLUX.2-klein-4B} \\
\cmidrule(lr){2-3}\cmidrule(lr){4-5}\cmidrule(l){6-8}
Category & iGPU & \makecell[r]{NPU\\(Ours)} & iGPU & \makecell[r]{NPU\\(Ours)} & iGPU & \makecell[r]{NPU\\(AMD)} & \makecell[r]{NPU\\(Ours)} \\
\midrule
Imagination & 55.3 & \textbf{55.9} & 53.3 & \textbf{54.1} & \textbf{62.5} & \textbf{62.5} & 61.0 \\
Entity & \textbf{64.9} & 64.6 & \textbf{74.9} & 73.8 & \textbf{70.7} & 66.9 & 67.0 \\
Text Rendering & \textbf{49.5} & 45.9 & 65.4 & \textbf{65.7} & \textbf{53.3} & 51.3 & 52.0 \\
Style & \textbf{75.1} & 74.6 & 77.1 & \textbf{78.0} & \textbf{82.2} & 80.3 & 80.6 \\
Affection & 75.1 & \textbf{77.0} & \textbf{80.3} & 80.1 & 82.0 & \textbf{82.2} & 81.3 \\
Composition & \textbf{82.8} & 81.0 & 88.5 & \textbf{90.3} & \textbf{87.6} & 86.3 & 83.8 \\
Long Text & \textbf{55.0} & 52.8 & \textbf{68.9} & 53.6 & \textbf{72.0} & 69.2 & 69.4 \\
\midrule
Overall alignment & 69.0 & \textbf{69.2} & \textbf{72.7} & 70.2 & \textbf{72.8} & 72.7 & 72.7 \\
Overall aesthetics & \textbf{61.7} & 59.9 & \textbf{72.5} & 71.4 & \textbf{72.9} & 69.8 & 68.8 \\
Overall average & \textbf{65.4} & 64.6 & \textbf{72.6} & 70.8 & \textbf{72.9} & 71.3 & 70.7 \\
\bottomrule
\end{tabular*}
\end{table}

\begin{figure}[t]
  \centering
  \newcommand{\qimg}[1]{\adjustbox{valign=m}{\includegraphics[width=0.32\columnwidth]{#1}}}%
  \begin{tabular}{@{}c@{\hspace{0.02\columnwidth}}c@{\hspace{0.02\columnwidth}}c@{}}

  {\footnotesize iGPU}
  & {\footnotesize\shortstack{NPU\\(AMD)}}
  & {\footnotesize\shortstack{NPU\\(Ours)}}
  \\[4pt]

  \multicolumn{3}{@{}l@{}}{\footnotesize\textit{(a) FLUX.2-klein-4B}} \\[2pt]

  \qimg{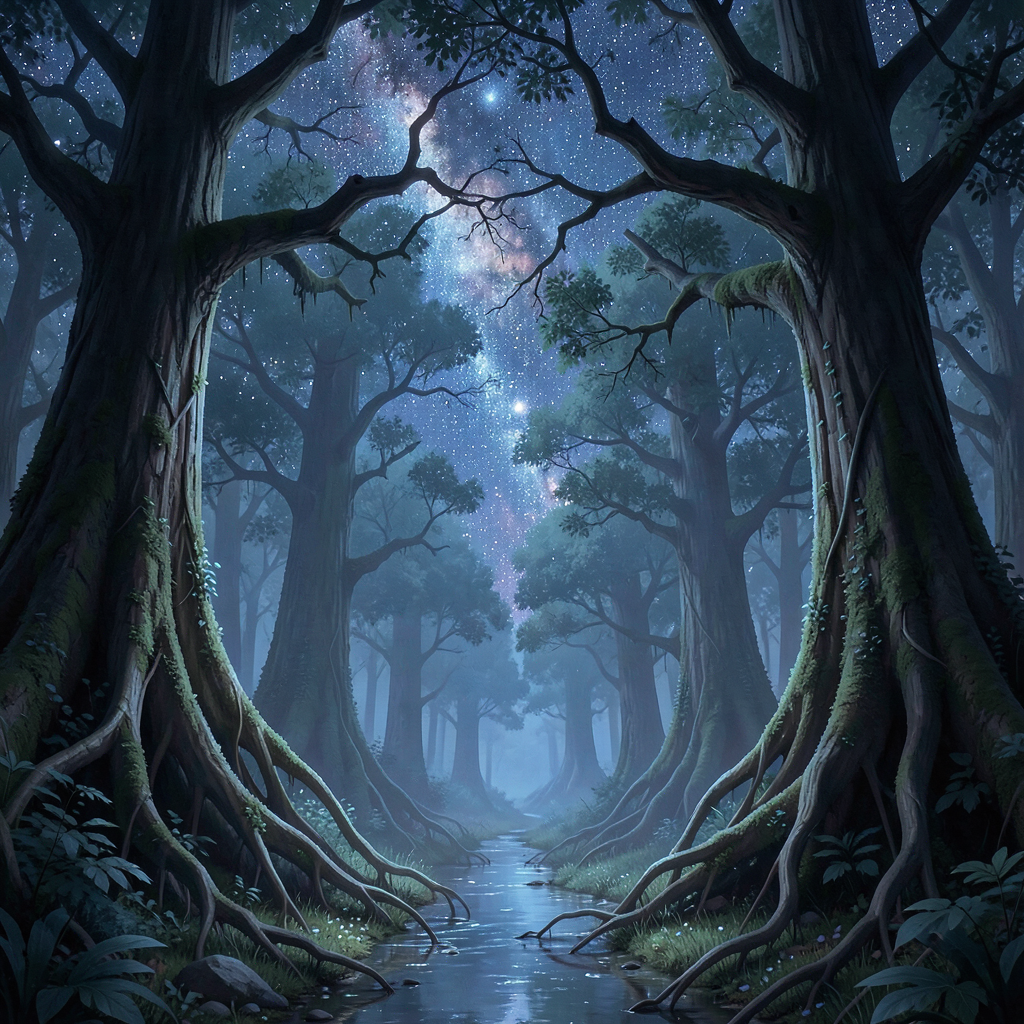}
  & \qimg{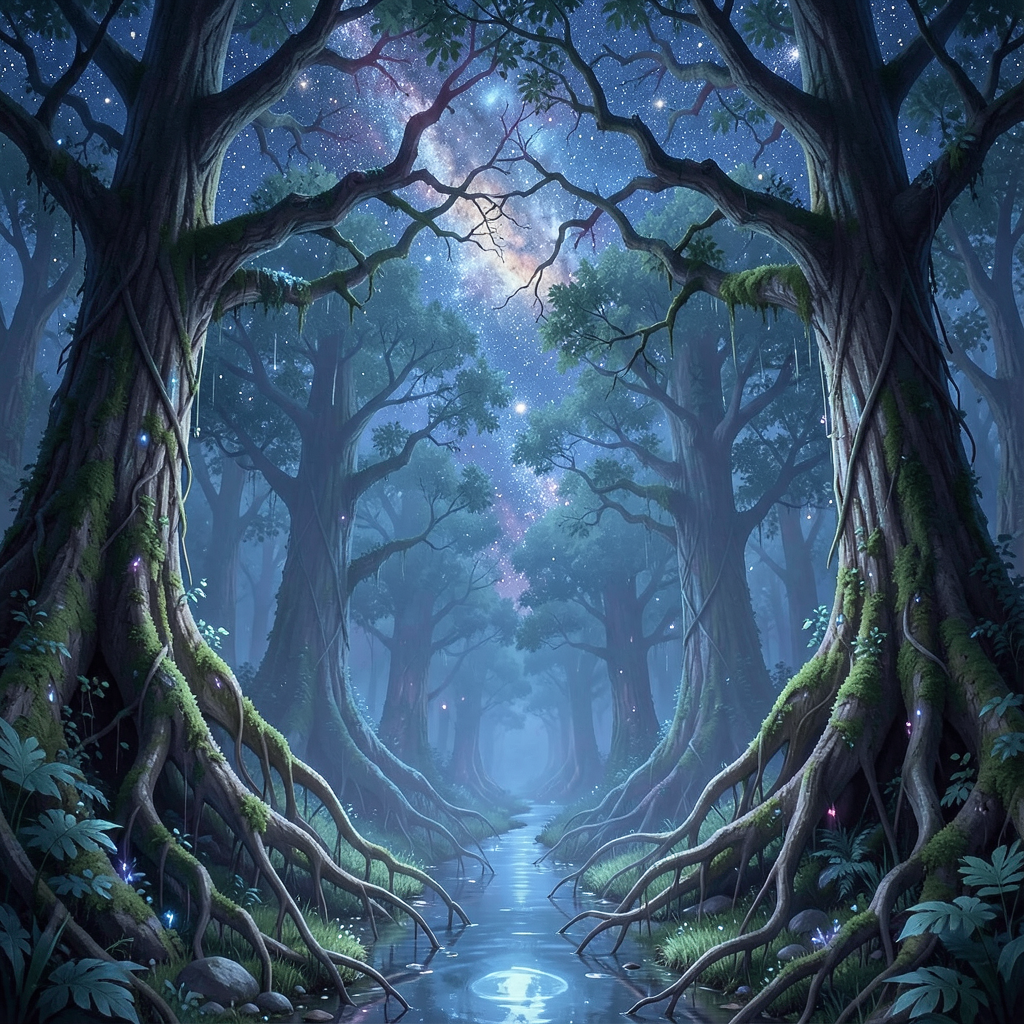}
  & \qimg{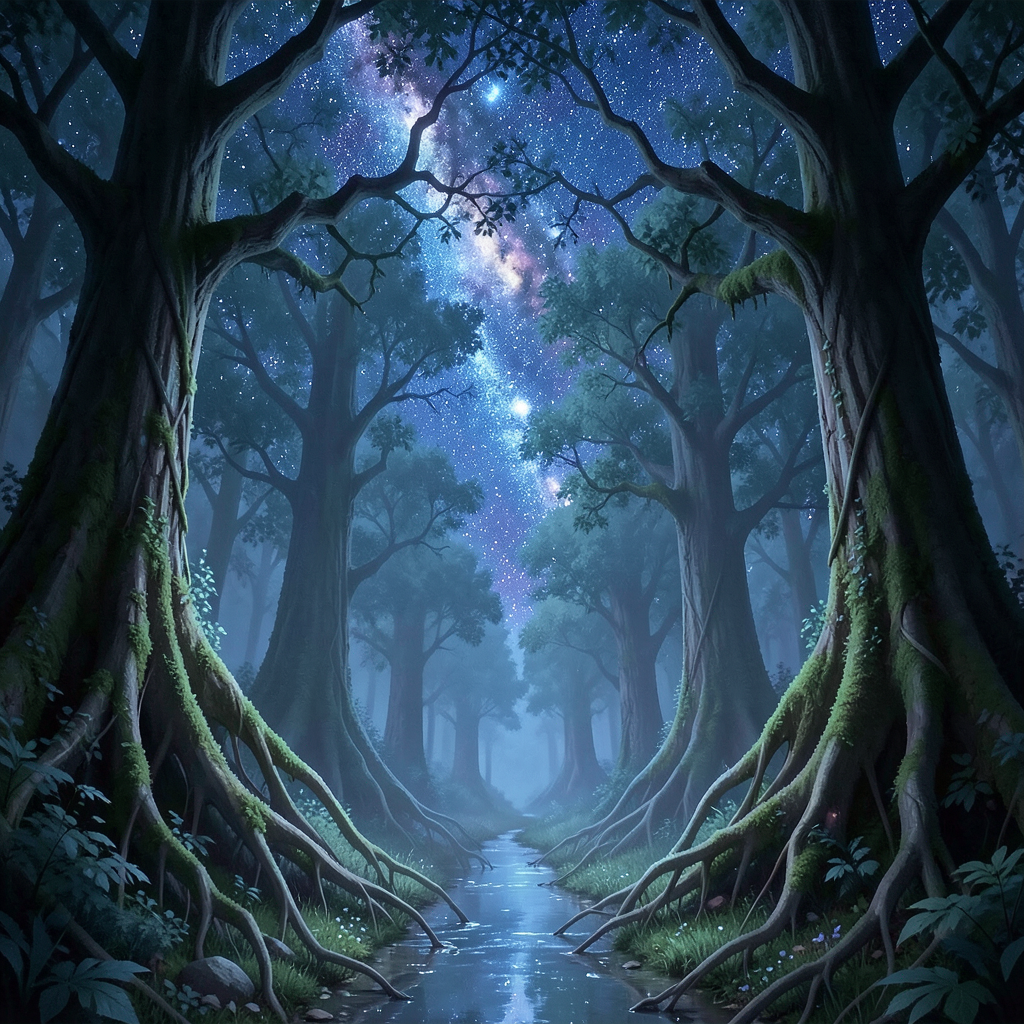}
  \\\noalign{\vskip 5pt}

  \multicolumn{3}{@{}l@{}}{\footnotesize\textit{(b) FLUX.1-schnell}} \\[2pt]

  \qimg{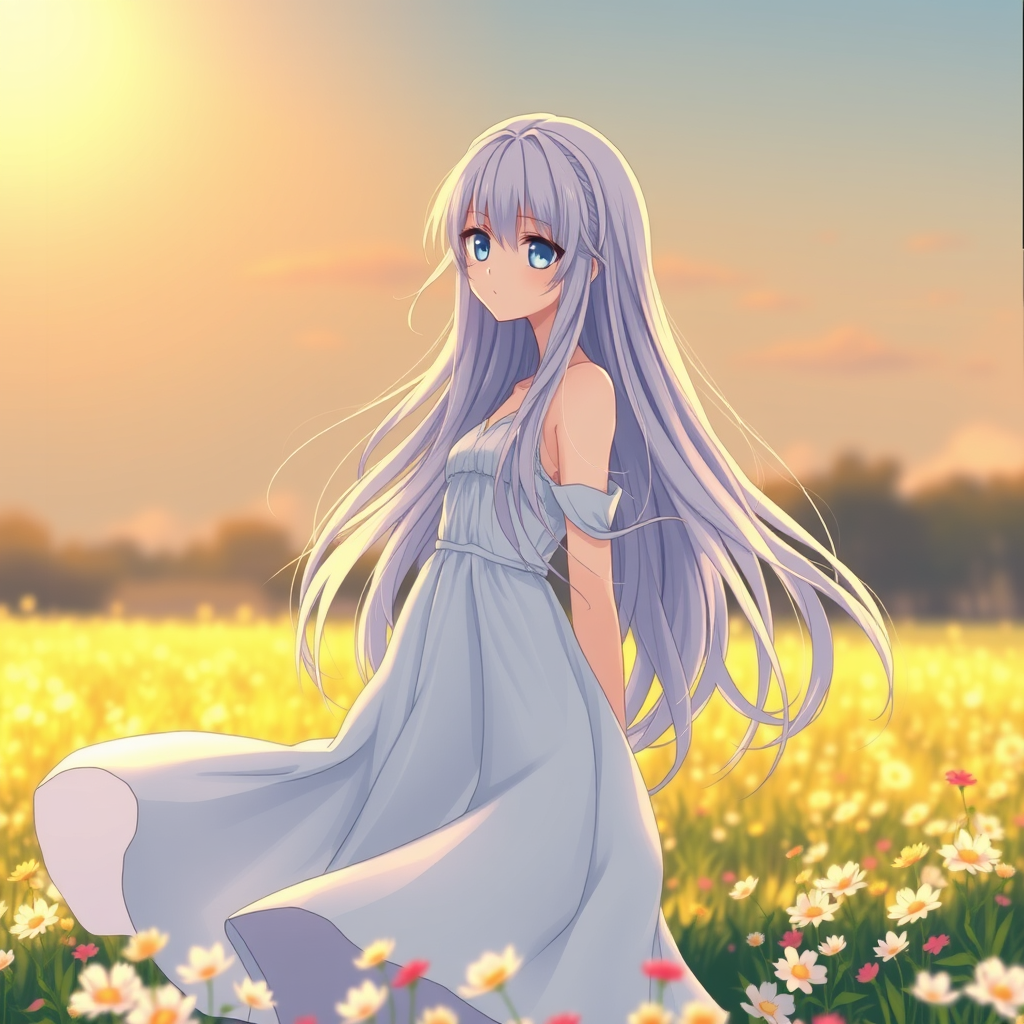}
  & \qimg{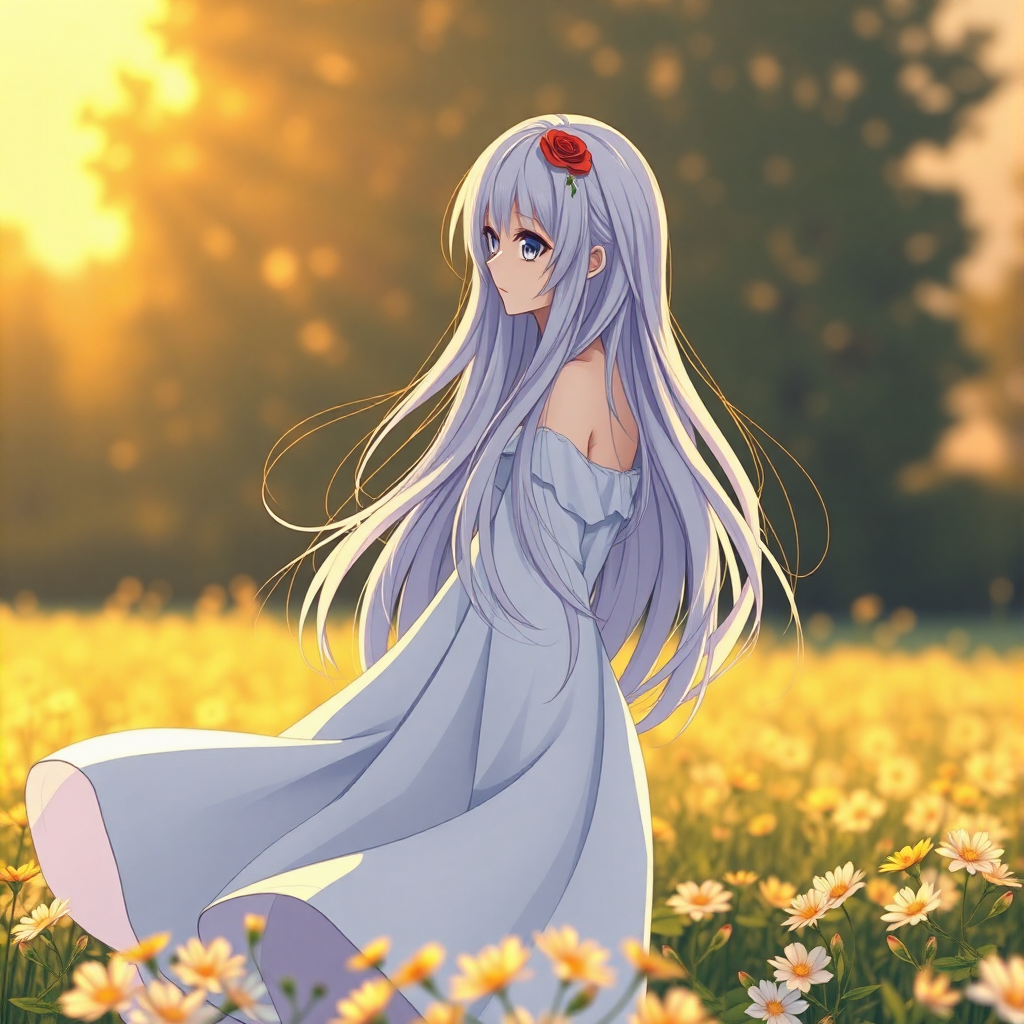}
  & \qimg{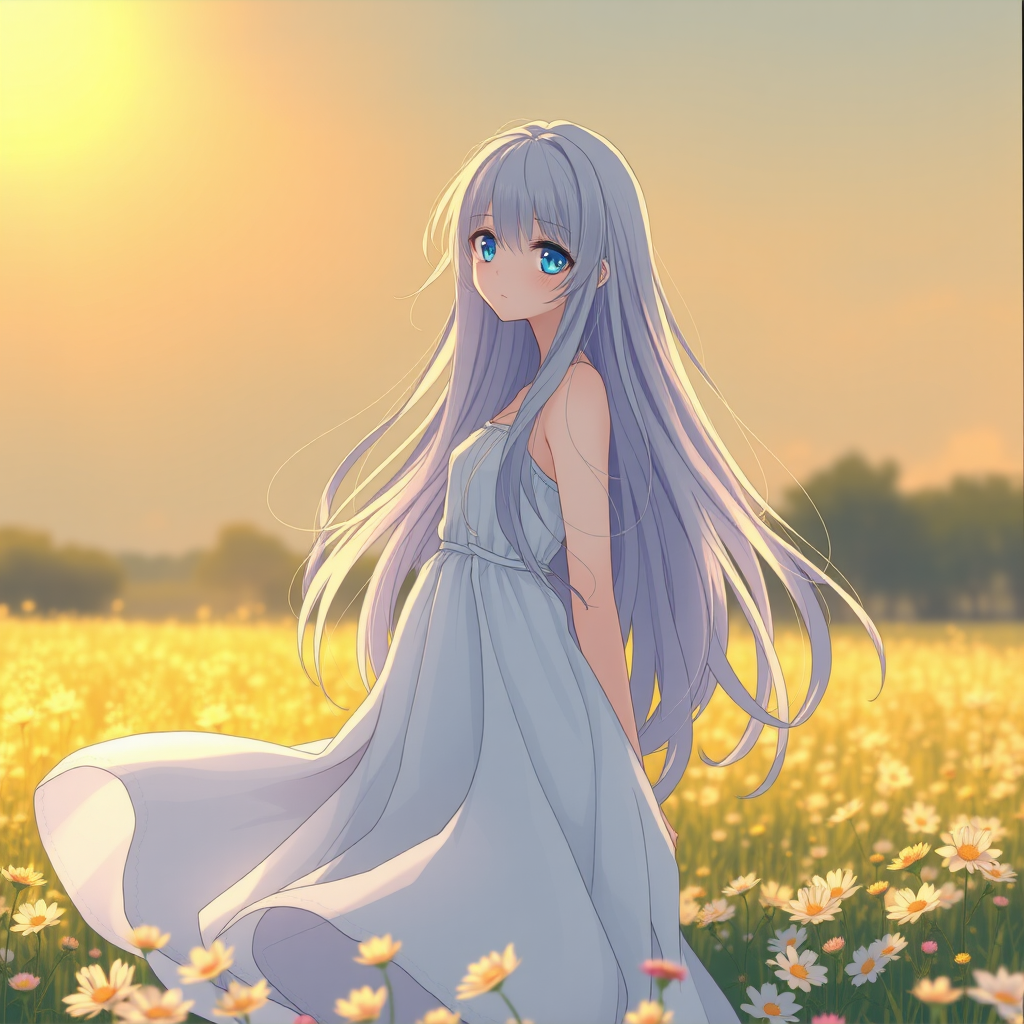}
  \\\noalign{\vskip 5pt}

  \multicolumn{3}{@{}l@{}}{\footnotesize\textit{(c) Z-Image-Turbo}} \\[2pt]

  \qimg{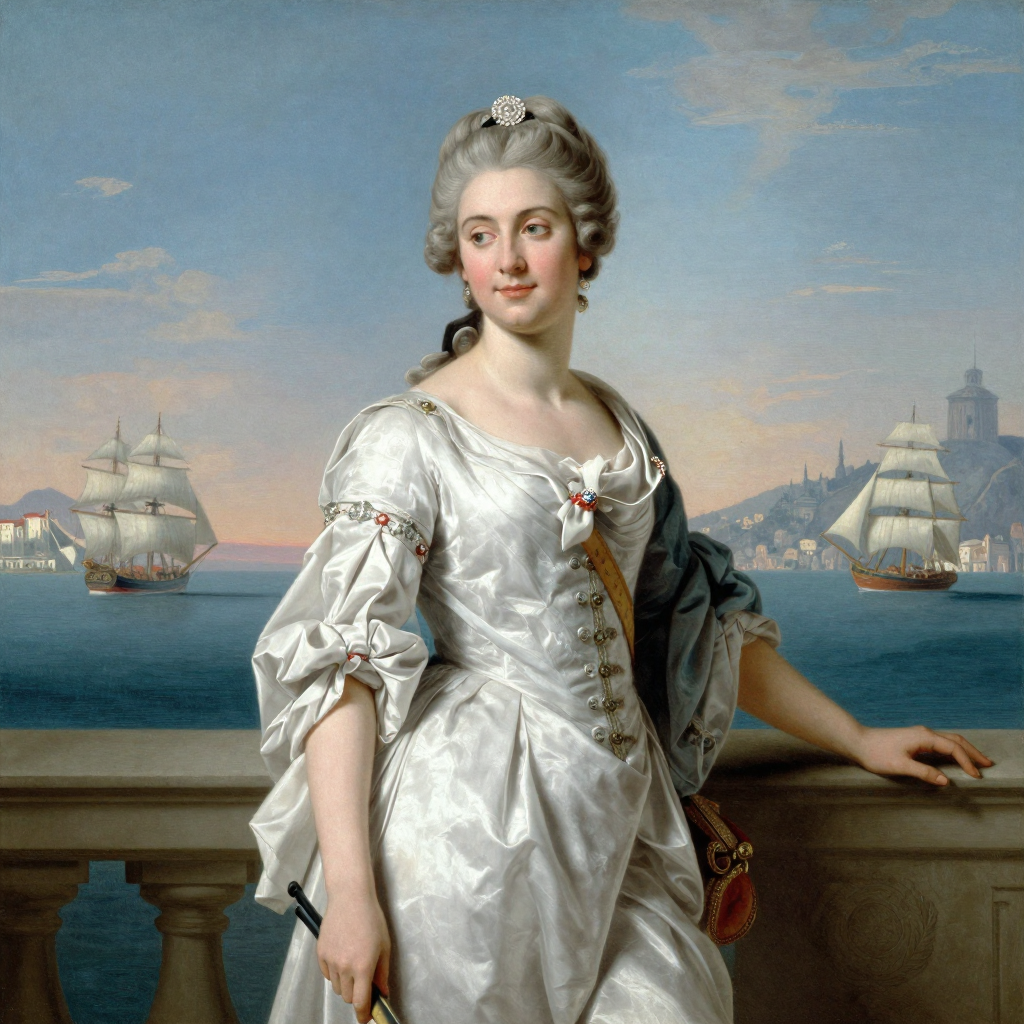}
  & \adjustbox{valign=m}{\footnotesize\shortstack{Not\\supported}}
  & \qimg{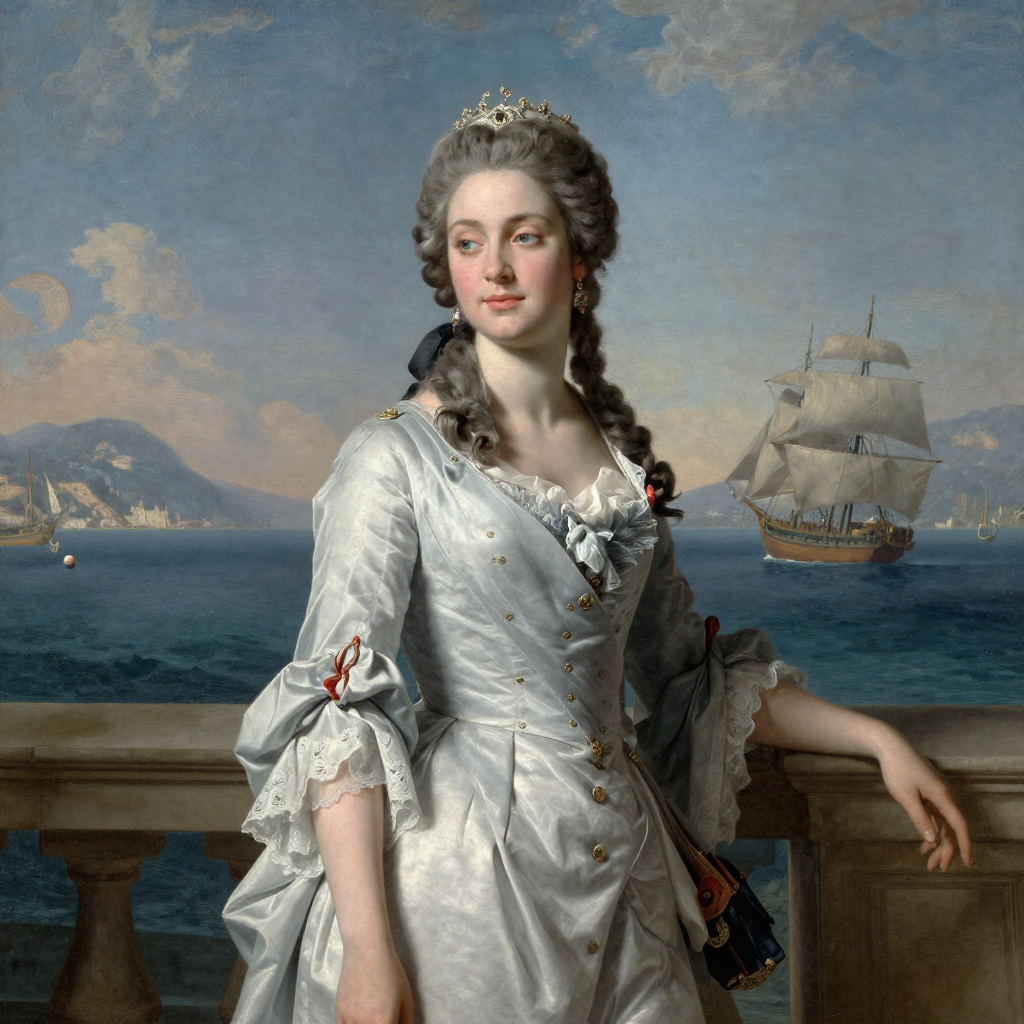}

  \end{tabular}

  \caption{Qualitative comparison across three diffusion models: FLUX.2-klein-4B, FLUX.1-schnell, and Z-Image-Turbo. Columns show the iGPU
(left), the Ryzen AI Software 1.8 NPU baseline (middle), and VigenFlow (right). Both FLUX models use four denoising steps and Z-Image-Turbo uses eight. The tested AMD demo did not run Z-Image-Turbo.}
  \label{z_img}
  \Description{Three implementations render a forest path and a woman
  in a field. The iGPU and VigenFlow also render a portrait by the sea.}
\end{figure}

\begin{figure}[t]
  \centering

  {\footnotesize
    \textbf{Editing instruction:}
    \textit{change the dress color from white to red.}
    \par
  }
  \smallskip

  \begin{minipage}[t]{0.49\columnwidth}
    \centering
    \includegraphics[width=\linewidth]
      {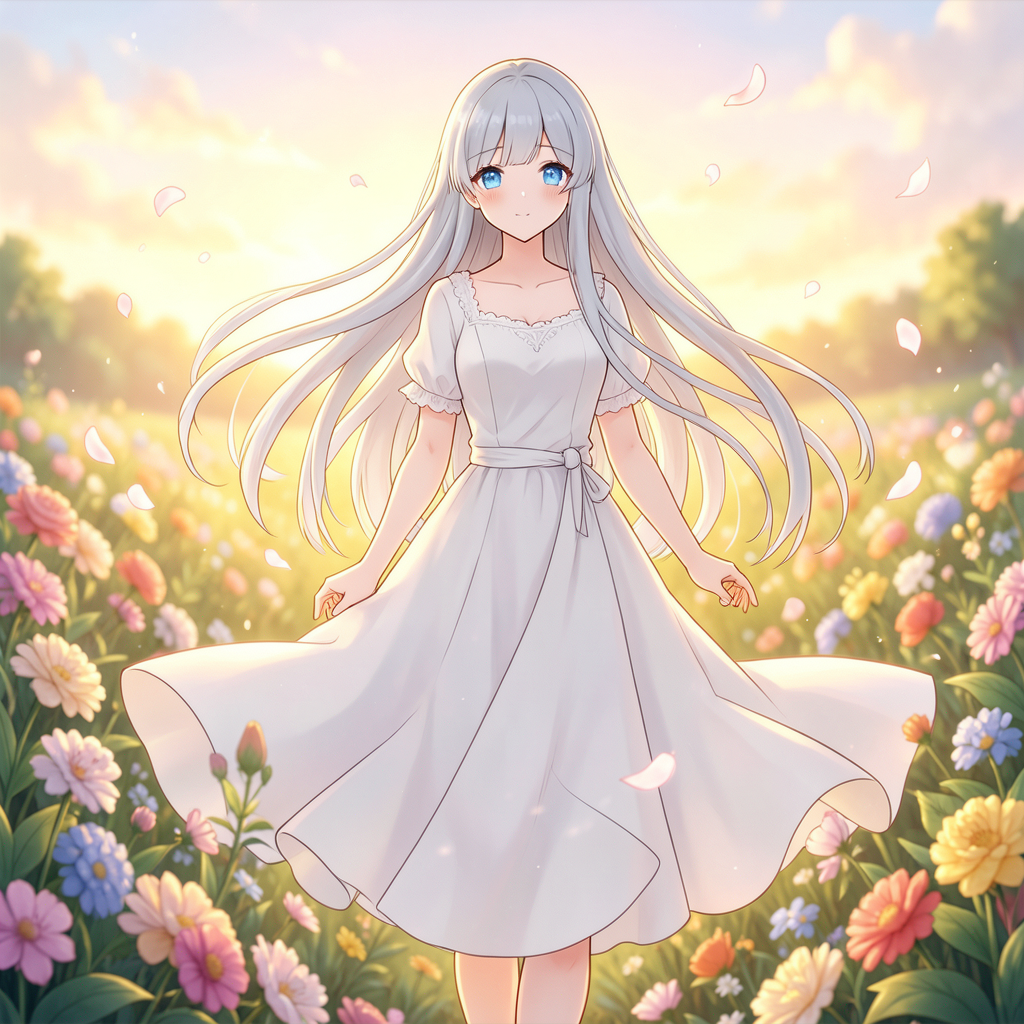}
    \par\smallskip
    {\footnotesize (a) Input image}
  \end{minipage}
  \hfill
  \begin{minipage}[t]{0.49\columnwidth}
    \centering
    \includegraphics[width=\linewidth]
      {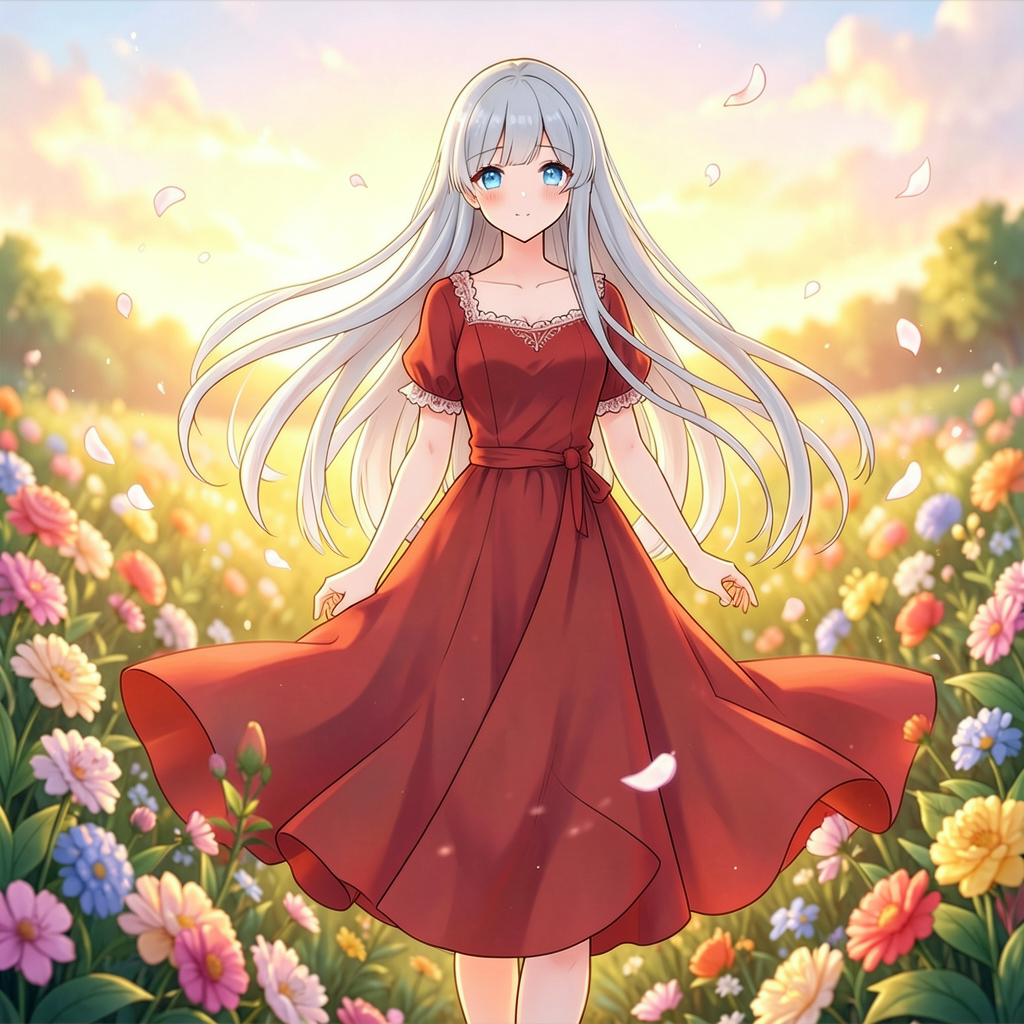}
    \par\smallskip
    {\footnotesize (b) Edited output (Ours)}
  \end{minipage}

  \caption{Image editing with FLUX.2-klein-4B on our NPU: input (left) and edited output (right).}
  \Description{The edited image shows the same woman in a red dress
  in place of the original white dress, with the flower field retained.}
  \label{fig:flux2_edit}
\end{figure}

\paragraph{Qualitative comparisons.}
Figure~\ref{z_img} compares outputs for matched prompts and seeds.
Both FLUX models use 256-token prompts.
Figure~\ref{fig:flux2_edit} demonstrates instruction-guided
image editing with FLUX.2-klein-4B. The model changes
the dress from white to red while largely preserving
the subject's pose and scene composition.

\par\penalty0\begingroup\dimen0=\pagegoal\advance\dimen0 by -\pagetotal
\ifdim\dimen0<6\baselineskip\vfil\break\fi\endgroup
\subsection{Kernel Performance}
\subsubsection{GEMM}
\label{sec:gemm_evaluation}

\paragraph{Comparison with prior work.}
We benchmark General GEMM and ATB-PR on the Ryzen AI~9 HX~PRO~370 NPU
and compare each with published results~\cite{wang2025can} at matching
matrix and tile dimensions, counting two floating-point operations per
multiply--accumulate (Table~\ref{tab:gemm_comparison}). At
$4096\times4096\times2048$, General GEMM reaches 30.3\,TFLOPS,
$1.25\times$ the throughput of Config.~1 and $1.06\times$ that of
Config.~3. It accumulates and writes BF16, so CPU kernels can consume
the output directly. At $3072\times4096\times1536$, ATB-PR reaches
35.9\,TFLOPS, $14.7\%$ above the published Config.~2 result. Of the 32 weight tiles per
column in each output panel, it retains 20 in columns 0--3 and 28 in
columns 4--7, and it splits each resident buffer into four chunks. The
published results come from separate experiments, so these ratios
compare complete implementations.

For a comparison on the same NPU and with the same version of the Peano
compiler, we also run the current open-source Config.~2, whose CT kernel
was rewritten for Peano~\cite{mliraieatbpeano}. The new kernel overlaps
the loads and stores of partial sums with computation across blocks. It
takes 988 cycles per call, versus about 1,335 implied by the published
per-core throughput. This version reaches 32.5\,TFLOPS, and ATB-PR is
$1.10\times$ as fast.

\begin{table}[!htbp]
  \centering
  \caption{GEMM throughput relative to Wang et al.~\cite{wang2025can}
    (their Table~2). Group headers give $M\times K\times N$, the L1 tile
    $m\times k\times n$, and $\rho$. BFP denotes \texttt{bfp16ebs8}.
    Config.~2 (Peano) is the current open-source
    version~\cite{mliraieatbpeano}, run on our NPU; the other Config.\ rows
    are published results. Ratios compare our kernel with each reference
    in its group.}
  \label{tab:gemm_comparison}
  \small
  \setlength{\tabcolsep}{1.5pt}
  \renewcommand{\arraystretch}{1.12}
  \begin{tabular*}{\columnwidth}{@{\extracolsep{\fill}}lccccrr@{}}
    \toprule
    Kernel & $A$ & $B$ & $C$ & Acc. & TFLOPS & Ours/ref. \\
    \midrule
    \multicolumn{7}{@{}l@{}}{$4096\times4096\times2048$\quad
      $128\times64\times128$\quad $\rho=4$} \\
    Config.~1 & BF16 & BFP & BF16 & BF16 & 24.3 & $1.25\times$ \\
    Config.~3 & BFP  & BFP & BFP  & BF16 & 28.5 & $1.06\times$ \\
    General GEMM (Ours) & BFP & BFP & BF16 & BF16 & \textbf{30.3} & $1.00\times$ \\
    \midrule
    \multicolumn{7}{@{}l@{}}{$3072\times4096\times1536$\quad
      $192\times128\times96$\quad $\rho=6$} \\
    Config.~2 & BFP & BFP & BFP & BFP & 31.3 & $1.15\times$ \\
    Config.~2 (Peano) & BFP & BFP & BFP & BFP & 32.5 & $1.10\times$ \\
    ATB-PR (Ours) & BFP & BFP & BFP & BFP & \textbf{35.9} & $1.00\times$ \\
    \bottomrule
  \end{tabular*}
  \ifdefined\Description
    \Description{General GEMM reaches 30.3 TFLOPS versus 24.3 and
      28.5 for Configs. 1 and 3. ATB-PR reaches 35.9 TFLOPS versus 31.3
      for the published Config. 2 and 32.5 for its current open-source
      Peano version, at the Config. 2 matrix and tile dimensions.}
  \fi
\end{table}

\begin{table}[t]
\centering
\caption{FLUX.2 VAE-decoder convolution latency at $1024{\times}1024$.
$k$: kernel size; $n$: number of layers (totals weighted by $n$). Split: CPU
im2row + NPU GEMM; Ours: both on the NPU. Speedup = baseline / Ours.}
\label{tab:npu_conv}
\tablesetup
\begin{tabular*}{\columnwidth}{@{\extracolsep{\fill}}lrcrrrrrr@{}}
\toprule
\multicolumn{4}{c}{Layer} & \multicolumn{3}{c}{Latency (ms)}
  & \multicolumn{2}{c}{Speedup} \\
\cmidrule(r){1-4} \cmidrule(lr){5-7} \cmidrule(l){8-9}
$C_{\mathrm{in}}\!\rightarrow\!C_{\mathrm{out}}$ & $H{\times}W$ & $k$ & $n$
  & iGPU & Split & Ours & iGPU & Split \\
\midrule
$512\!\rightarrow\!512$ & $128^2$  & 3 & 10 & 11.0  & 15.2  & \textbf{5.3}  & $2.1\times$ & $2.9\times$ \\
$512\!\rightarrow\!512$ & $256^2$  & 3 & 7  & 44.1  & 47.6  & \textbf{17.7} & $2.5\times$ & $2.7\times$ \\
$512\!\rightarrow\!512$ & $512^2$  & 3 & 1  & 193.2 & 130.0 & \textbf{57.4} & $3.4\times$ & $2.3\times$ \\
$512\!\rightarrow\!256$ & $512^2$  & 3 & 1  & 96.5  & 130.0 & \textbf{36.9} & $2.6\times$ & $3.5\times$ \\
$256\!\rightarrow\!256$ & $512^2$  & 3 & 5  & 52.2  & 69.2  & \textbf{19.5} & $2.7\times$ & $3.5\times$ \\
$256\!\rightarrow\!128$ & $1024^2$ & 3 & 1  & 144.2 & 276.0 & \textbf{46.8} & $3.1\times$ & $5.9\times$ \\
$128\!\rightarrow\!128$ & $1024^2$ & 3 & 5  & 77.8  & 185.5 & \textbf{23.5} & $3.3\times$ & $7.9\times$ \\
$256\!\rightarrow\!256$ & $1024^2$ & 3 & 1  & 293.7 & 274.9 & \textbf{62.1} & $4.7\times$ & $4.4\times$ \\
$512\!\rightarrow\!256$ & $512^2$  & 1 & 1  & 67.9  & \textbf{18.3} & \textbf{18.3} & $3.7\times$ & $1.0\times$ \\
$256\!\rightarrow\!128$ & $1024^2$ & 1 & 1  & 79.4  & \textbf{35.8} & \textbf{35.8} & $2.2\times$ & $1.0\times$ \\
\midrule
\multicolumn{4}{c}{Total} & 1943.6 & 2623.7 & \textbf{649.2} & $3.0\times$ & $4.0\times$ \\
\bottomrule
\end{tabular*}
\end{table}

\paragraph{Effect of weight reuse.}
To isolate weight reuse, we compare ATB-PR with ATB-WS on the FLUX.2
FFN expansion ($4608\times3072\times18432$), using the same NPU (32 CTs
at 1.81\,GHz), the same $192\times128\times96$ tile, and BFP16
arithmetic. Both schedules fix
one weight panel and traverse all six token blocks before advancing to
the next. ATB-WS fetches all 24 weight tiles per column and panel for
each 768-row block, whereas ATB-PR retains 20 or 22 tiles across these
blocks, which reduces estimated off-chip weight reads from 364.50 to
98.72\,MiB ($72.9\%$). To make room for the weights, ATB-PR stages 256
activation features at a time instead of 512. We alternate builds over
five runs, record the average NPU call time over 500 calls after 20
warmups in each run, and compare the lowest run average of each build.
The five averages of a build differ by at most 0.17\,ms.

ATB-WS takes 14.88\,ms per call (35.1\,TFLOPS). With a single resident
chunk, ATB-PR takes 13.64\,ms (38.3\,TFLOPS); this comparison includes
the change in activation buffering. With both buffer sizes fixed,
dividing the resident buffer into chunks lets the CTs consume the first
chunk while DMA fills the others. Two chunks take 13.13\,ms
(39.7\,TFLOPS) and four take 12.98\,ms, a further $4.8\%$ reduction from
one chunk. Overall, ATB-PR reaches 40.2\,TFLOPS, a $1.15\times$ speedup
over ATB-WS.

\begin{table*}[t]
\centering
\caption{E2E latency and platform energy per $1024\times1024$ image with
four denoising steps. Speedup and energy ratio divide each baseline by
ours. Bold marks the lowest latency and energy for each model.}
\label{tab:e2e_latency}
\tablesetup
\begin{tabular*}{\textwidth}{@{\extracolsep{\fill}}llrrrrrrrrrrr@{}}
\toprule
& & \multicolumn{6}{c}{Latency (s)} & \multicolumn{2}{c}{Best performance}
  & \multicolumn{3}{c}{Best power efficiency}\\
\cmidrule(lr){3-8} \cmidrule(lr){9-10} \cmidrule(l){11-13}
Model & Device & Text enc. & Denoising & Per step & VAE dec. & E2E & Speedup
  & Energy (J) & Ratio & E2E (s) & Energy (J) & Ratio\\
\midrule
FLUX.2-klein-4B & NPU (Ours) & \textbf{0.29} & \textbf{5.5} & \textbf{1.38} & 1.05 & \textbf{6.84} & $1.00\times$ & \textbf{410.6} & $1.00\times$ & \textbf{8.91} & \textbf{307.6} & $1.00\times$\\
(256 tokens) & NPU (AMD) & 0.43 & 8.8 & 2.20 & \textbf{0.84} & 10.07 & $1.47\times$ & 464.5 & $1.13\times$ & 10.30 & 386.0 & $1.25\times$\\
& iGPU & 0.60 & 28.2 & 7.06 & 3.66 & 32.5 & $4.75\times$ & 1613.2 & $3.93\times$ & 35.96 & 1205.8 & $3.92\times$\\
\midrule
FLUX.1-schnell & NPU (Ours) & -- & -- & -- & -- & \textbf{18.2} & $1.00\times$ & 1025.8 & $1.00\times$ & 24.05 & \textbf{845.5} & $1.00\times$\\
(256 tokens) & NPU (AMD) & 1.16 & 20.7 & 5.17 & \textbf{0.84} & 22.70 & $1.25\times$ & \textbf{1018.5} & $0.99\times$ & \textbf{23.59} & 861.8 & $1.02\times$\\
& iGPU & \textbf{0.96} & 92.4 & 23.11 & 4.69 & 98.1 & $5.39\times$ & 4782.7 & $4.66\times$ & 104.48 & 3527.0 & $4.17\times$\\
\midrule
Z-Image-Turbo & NPU (Ours) & \textbf{0.52} & \textbf{15.5} & \textbf{3.88} & \textbf{1.02} & \textbf{17.04} & $1.00\times$ & \textbf{914.2} & $1.00\times$ & \textbf{21.56} & \textbf{763.6} & $1.00\times$\\
(512 tokens) & iGPU & 1.15 & 60.9 & 15.24 & 4.93 & 67.0 & $3.93\times$ & 3364.8 & $3.68\times$ & 69.22 & 2383.1 & $3.12\times$\\
\bottomrule
\end{tabular*}
\par\smallskip
{\footnotesize\raggedright\textit{Note:} E2E latency sums text encoding,
denoising (all four steps), and VAE decoding; stage times may differ from
totals due to rounding. Best-performance energy was measured in runs
separate from the latencies on the left. The tested AMD demo did not run
Z-Image-Turbo. For FLUX.1-schnell on our NPU, we report only E2E
latency.\par}
\end{table*}

\subsubsection{ChunkAttn}
\label{sec:ca-results}
Figure~\ref{fig:chunkattn} (bottom) reports the latency of one
attention operation as we apply the optimizations of
Section~\ref{sec:chunkattn} cumulatively. Every bar measures the
same operation, with 24 heads of width 128 and, per head, 4,608 padded
queries and 4,224 padded keys and values, so the differences come from the kernel alone. After one
warmup, we time 500 calls in each of five runs, from launch to
completion, excluding host packing and buffer synchronization, and
report the average call time.

Together, the four optimizations cut latency by about 25\%
(Figure~\ref{fig:chunkattn}, bottom). Most of the gain comes from (b),
which runs softmax directly on tiles and unrolls the $PV$ reduction. The
optimized kernel matched the original byte for byte on eight captured
inputs and 14 mask cutoffs.

\subsubsection{FlowCNN}
\label{sec:vae_evaluation}

Table~\ref{tab:npu_conv} compares our design with two baselines on
representative convolutions of the FLUX.2 VAE decoder: the iGPU, and
Split, which runs im2row on the CPU and the same GEMM as ours on the NPU.
Weighted by layer count, these convolutions take 649.2\,ms with our
design, versus 1943.6\,ms on the iGPU ($3.0\times$) and 2623.7\,ms with
Split ($4.0\times$).

For $3\times3$ convolutions, our design is 2.1--4.7$\times$ faster than
the iGPU and 2.3--7.9$\times$ faster than Split. Because both use the
same GEMM, the gain over Split comes from on-chip im2row. For $1\times1$ convolutions, which
need no im2row, both NPU designs run the same GEMM and are
2.2--3.7$\times$ faster than the iGPU.

Full VAE decoding takes 1.05\,s on our NPU and 3.66\,s on the iGPU
(Table~\ref{tab:e2e_latency}). The AMD NPU baseline is faster, at 0.84\,s.

\subsection{End-to-End Performance}
\subsubsection{Denoising Performance}
\label{sec:denoising_evaluation}
Table~\ref{tab:runtime_breakdown} profiles one denoising step of
FLUX.2-klein-4B with a 512-token prompt, which yields 4,608 tokens across 25
Transformer blocks. The step takes 1477.1~ms, of which GEMM and attention
account for 906.9~ms (61.4\%) and 350.7~ms (23.7\%), respectively. The FFN
up/gate projection is the most expensive GEMM, at 390.9~ms. Exposed CPU and synchronization time adds another
13.5\%.
\begin{table}[t]
\centering
\caption{Runtime of one FLUX.2-klein-4B denoising step on the NPU
(512-token prompt; 4,608 tokens). Block times are averaged
over 25 blocks. Shapes summarize single-stream projections,
with QKV combining three GEMMs.}
\label{tab:runtime_breakdown}
\tablesetup
\begin{tabular*}{\columnwidth}{@{\extracolsep{\fill}}lcrrrr@{}}
\toprule
 & & \multicolumn{2}{c}{Time (ms)} & Share & \\
\cmidrule(lr){3-4}
Component & $K{\times}N$ & Block & Step & (\%) & TFLOPS \\
\midrule
NPU: GEMM (total)    & --                  & 36.3 & 906.9 & 61.4 & 32.2 \\
\quad QKV projection & $3072{\times}9216$  & 9.3 & 233.2 & 15.8 & 28.9 \\
\quad Out + FFN down & $12288{\times}3072$ & 11.3 & 282.8 & 19.1 & 31.8 \\
\quad FFN up/gate    & $3072{\times}18432$ & 15.6 & 390.9 & 26.5 & 34.5 \\
NPU: Attention       & --                  & 14.0 & 350.7 & 23.7 & 18.6 \\
NPU: other           & --                  & 0.4 & 10.5 & 0.7 & -- \\
CPU (exposed)        & --                  & 5.8 & 145.8 & 9.9 & -- \\
Sync (exposed)       & --                  & 2.2 & 54.2 & 3.7 & -- \\
Other (host)         & --                  & 0.4 & 8.9 & 0.6 & -- \\
\midrule
Total                & --                  & 59.1 & 1477.1 & 100.0 & -- \\
\bottomrule
\end{tabular*}
\par\smallskip
{\footnotesize\raggedright\textit{Note:} The last column reports
profiled rates at two FLOPs per multiply--accumulate. Attention
counts only $QK^{\top}$ and $PV$. Totals may differ due to rounding.\par}
\end{table}

\paragraph{Throughput accounting.}
The rates in Table~\ref{tab:runtime_breakdown} count padded rows. Each
of the five double-stream blocks pads the 4,096 image tokens to 4,608
rows and the 512 text tokens to 768 rows, for 119,040 rows across all
25 blocks. Counting only the 4,608 valid rows per block gives
31.2\,TFLOPS overall and 28.0, 30.8, and 33.4\,TFLOPS for the three
GEMM rows.

\subsubsection{Generation Latency and Energy}
\label{sec:e2e_results}
Table~\ref{tab:e2e_latency} compares four-step generation at
$1024\times1024$. VigenFlow is $3.93$--$5.39\times$ faster than the iGPU
across the three models. Compared with the AMD NPU baseline, it is
$1.47\times$ faster on FLUX.2 and $1.25\times$ faster on FLUX.1.

At best power efficiency, VigenFlow achieves $3.12$--$4.17\times$ the
energy efficiency of the iGPU and $1.02$--$1.25\times$ that of the AMD
NPU. At best performance, the AMD NPU uses slightly less energy on FLUX.1
(1018.5 vs.\ 1025.8\,J).

\paragraph{Host memory.}
During generation, peak host-process resident set size
was 6.96\,GiB for FLUX.2-klein-4B, 8.35\,GiB for Z-Image-Turbo, and
10.63\,GiB for FLUX.1-schnell.

\subsubsection{Adaptation to Other Token Counts}
\label{sec:runtime-overhead}
Table~\ref{tab:e2e_more} reports latency at other image
sizes. From $512\times512$ to $1536\times1536$, the token count
grows by 6.3--7.4$\times$ and the time per step by 6.1--7.5$\times$ across
the three models. FLUX.2 editing takes 17.71\,s with a $1024\times1024$
reference and 25.06\,s with an added $1344\times768$ one.

The host cost of changing shapes is small. In a separate single-thread
benchmark, building one instruction stream for ATB-PR, ATB-WS, ChunkAttn,
or FlowCNN took 10.1 to 139.0\,$\mu$s (median over 101 calls after ten
warm-ups, excluding template initialization and submission), while one
$1024\times1024$ attention call takes 14.0\,ms. One 7.69\,KiB ChunkAttn
template also replaces the generation and editing streams (510.6\,KiB), a
$98.5\%$ reduction.

\begin{table}[t]
\centering
\caption{NPU latency (s) of VigenFlow at different output and reference
sizes. Step: one denoising step.}
\label{tab:e2e_more}
\tablesetup
\begin{tabular*}{\columnwidth}{@{\extracolsep{\fill}}lrrrrrrr@{}}
\toprule
& & \multicolumn{2}{c}{FLUX.2} & \multicolumn{2}{c}{FLUX.1}
  & \multicolumn{2}{c}{Z-Image}\\
\cmidrule(lr){3-4} \cmidrule(lr){5-6} \cmidrule(l){7-8}
Size & Tokens & Step & E2E & Step & E2E & Step & E2E\\
\midrule
\multicolumn{8}{@{}l}{\textit{Generation (output size)}}\\
$512\times512$ & 1,536 & 0.63 & 3.47 & 1.60 & 7.83 & 1.22 & 10.89\\
$1344\times768$ & 4,544 & 1.57 & 8.17 & 4.10 & 18.75 & 3.85 & 32.64\\
$1024\times1024$ & 4,608 & 1.48 & 7.44 & 4.11 & 18.2 & 3.86 & 32.60\\
$1536\times1536$ & 9,728 & 3.84 & 19.47 & 9.82 & 43.60 & 9.15 & 76.46\\
\midrule
\multicolumn{8}{@{}l}{\textit{Editing (reference size; output $1024\times1024$)}}\\
$1344\times768$ & 8,640 & 3.30 & 15.8 & -- & -- & -- & --\\
$1024\times1024$ & 8,704 & 3.80 & 17.71 & -- & -- & -- & --\\
Both of the above & 12,736 & 5.42 & 25.06 & -- & -- & -- & --\\
\bottomrule
\end{tabular*}
\par\smallskip
{\footnotesize\raggedright\textit{Note:} FLUX.2 and FLUX.1 use four steps
and Z-Image uses eight. Token counts include 512 text tokens; FLUX.1 uses
256, so its counts are 256 lower. Editing E2E latency includes VAE
encoding. At $1024\times1024$, the FLUX.2 results and the
FLUX.1 E2E latency (Table~\ref{tab:e2e_latency}) come from separate runs.\par}
\end{table}

%% file: sections/conclusion.tex
\section{Conclusion}
VigenFlow accelerates DiT image generation and editing on AMD Ryzen AI
NPUs by keeping frequently reused data on chip. ATB-PR retains weights
across token blocks, ChunkAttn keeps the online softmax state local to
each CT, and FlowCNN forms convolution inputs on chip and reuses input
rows across windows. The host preserves these reuse patterns across
image sizes by specializing each operator's instruction template.

On a Ryzen AI~9 HX~PRO~370, VigenFlow was $3.93$--$5.39\times$ faster
than the iGPU and, with 256-token prompts,
$1.47\times$ faster than the Ryzen AI Software~1.8 NPU baseline on FLUX.2
and $1.25\times$ faster on FLUX.1. At the best power efficiency setting,
it achieved $3.12$--$4.17\times$ the energy efficiency of the iGPU, while
overall PRISM-Bench scores were 0.8--2.2 points lower.